\documentclass[journal]{IEEEtran}
\IEEEoverridecommandlockouts

\usepackage[utf8]{inputenc}
\usepackage[T1]{fontenc}
\usepackage{cite}
\usepackage{url}
\usepackage{amsmath,amssymb}

\usepackage{amsthm}
\usepackage{mathtools}
\usepackage{booktabs}
\usepackage{array}
\usepackage{tabularx}
\usepackage{enumitem}
\usepackage{xcolor}
\usepackage{tikz}
\usetikzlibrary{positioning,fit,arrows.meta,calc}
\usepackage{algorithm}
\usepackage{algpseudocode}
\usepackage[capitalise,noabbrev]{cleveref}
\crefname{appendix}{Appendix}{Appendices}
\newif\ifanon \anonfalse
\newif\iffull \fulltrue
\newcommand{\appref}[1]{\iffull\cref{#1}\else the full version\fi}
\newcommand{\Appref}[1]{\iffull\Cref{#1}\else The full version\fi}

\newtheorem{theorem}{Theorem}
\newtheorem{lemma}[theorem]{Lemma}
\newtheorem{corollary}[theorem]{Corollary}
\newtheorem{assumption}{Assumption}
\theoremstyle{definition}
\newtheorem{definition}{Definition}
\theoremstyle{remark}
\newtheorem{remark}{Remark}

\newcommand{\R}{\mathcal{R}}
\newcommand{\Rq}{\mathcal{R}_q}
\newcommand{\Z}{\mathbb{Z}}

\newcommand{\Setup}{\mathsf{Setup}}
\newcommand{\KGen}{\mathsf{KGen}}
\newcommand{\Sign}{\mathsf{Sign}}
\newcommand{\iVrfy}{\mathsf{iVrfy}}
\newcommand{\sVrfy}{\mathsf{sVrfy}}
\newcommand{\wVrfy}{\mathsf{wVrfy}}
\newcommand{\pVrfy}{\mathsf{pVrfy}}
\newcommand{\Agg}{\mathsf{Aggregate}}
\newcommand{\Verify}{\mathsf{Verify}}
\newcommand{\Com}{\mathsf{Com}}
\newcommand{\Reg}{\mathsf{Reg}}
\newcommand{\CReg}{C_{\mathsf{Reg}}}
\newcommand{\Hagg}{H_{\mathsf{agg}}}
\newcommand{\KOTS}{\mathsf{KOTS}}
\newcommand{\HVC}{\mathsf{HVC}}
\newcommand{\PCS}{\mathsf{RC}}
\newcommand{\Scheme}{\mathsf{LaWMTS}}
\newcommand{\Adv}{\mathrm{Adv}}
\newcommand{\Wadv}{W_{\mathsf{adv}}}
\newcommand{\WQ}{W_{\mathcal{Q}}}
\newcommand{\eqf}{\mathsf{eq}}

\title{$\Scheme$: Non-Interactive Lattice Stake Certificates\\with Verifier-Chosen Thresholds}

\ifanon\author{Anonymous submission}\else
\author{Khadijeh~Bagheri, Hassan~Khodaiemehr, and Chen~Feng%
\thanks{K. Bagheri, H. Khodaiemehr and C. Feng are with the School of Engineering, Faculty of Applied Science, University of British Columbia (Okanagan Campus), Kelowna, BC, Canada (e-mail: \{khadijeh.bagheri, hassan.khodaiemehr, chen.feng\}@ubc.ca).}%
\thanks{This work was supported by the Natural Sciences and Engineering Research Council of Canada (NSERC) through Alliance Grant ALLRP~613903-25.}}
\fi

\renewcommand{\thesection}{\arabic{section}}
\renewcommand{\thesectiondis}{\arabic{section}}
\renewcommand{\thesubsection}{\thesection.\arabic{subsection}}
\renewcommand{\thesubsectiondis}{\thesection.\arabic{subsection}}

\makeatletter
\renewcommand\section{\@startsection{section}{1}{\z@}{3.0ex plus 1.5ex minus 1.5ex}{0.7ex plus 1ex minus 0ex}{\normalfont\normalsize\centering\bfseries}}
\renewcommand\subsection{\@startsection{subsection}{2}{\z@}{3.5ex plus 1.5ex minus 1.5ex}{0.7ex plus .5ex minus 0ex}{\normalfont\normalsize\bfseries}}
\makeatother

\begin{document}
\maketitle

\begin{abstract}
Proof-of-stake consensus needs a certificate that validators holding a given fraction of the stake signed a block. A post-quantum replacement for aggregate BLS should let validators sign without interaction, count stake as weight, let the verifier choose the threshold, and be checkable against a short commitment to the validator registry. Lattice synchronized multi-signatures (Squirrel, Chipmunk, Lemur, Lemur+) certify only a list of keys, and the only lattice weighted threshold signature needs two signing rounds. We present $\Scheme$, which keeps Lemur's non-interactive one-time signing and Lemur+'s opening proof and replaces the aggregate-key computation by a proof. The registry is committed once per epoch with Greyhound; a ring-valued sumcheck with challenges from a set of size $q^8$ reduces the claim about the aggregate key and the total weight $W$ to one evaluation of the commitment, which is proved together with Lemur+'s opening in a single LaBRADOR proof with a separate norm check per part. The verifier holds only the registry commitment, does $O(N\alpha_w)$ work, and accepts for any threshold $T\le W$. We prove unforgeability in the ROM under MSIS and (search) MLWE: against slot-fresh forgeries in the plain public-key model, and against equivocation with registered keys and, for $N=2^{10}$, in the plain model. To do so we reduce a multi-hash variant of Lemur's Dual Hint-MLWE to MLWE,  with both smoothing conditions of Peikert's convolution theorem made explicit.{} Our end-to-end implementation, with all components at 128-bit core-SVP and the widths of the registered-key and slot-fresh results, gives aggregates of 85--97\,KiB and verification in 0.3--1.1\,s for $2^{10}$--$2^{15}$ validators.
\end{abstract}


\section{Introduction}

\IEEEPARstart{I}{n} a proof-of-stake (PoS) chain, every slot needs a certificate showing that validators holding at least a threshold $T$ of the stake approved a block. Today this is an aggregate BLS signature together with a bitmap, and pairing-based weighted threshold signatures~\cite{das2023threshold,garg2024hints} bring it below 1\,KB. None of these survive a quantum adversary. A post-quantum replacement should keep what makes them useful: signers should sign independently, without interaction; stakes should count as weights; the verifier should be free to choose the threshold $T$ when it checks the certificate; and it should only need a short state, rather than, say, $10^6$ public keys of 5\,KB each.

As far as we know, no post-quantum scheme offers all four at a practical size (\cref{sec:comparison} compares seventeen schemes with ours). The synchronized lattice multi-signatures Squirrel~\cite{fleischhacker2022squirrel}, Chipmunk~\cite{fleischhacker2023chipmunk}, Lemur~\cite{lemur2026} and Lemur+~\cite{lemurplus2026}, the lattice-based aggregation of Falcon signatures~\cite{aardal2024labrador,lyubashevsky2024lazer,orthus2026,aerie2026}, and Ethereum's hash-based leanSig with SNARK aggregation~\cite{drake2025hashbased,leanmultisig2026} are all non-interactive, but they certify a list of keys and know nothing of weights, and their verifiers need every key. Jiang et al.~\cite{jiang2026latticewts} do handle weights and thresholds, at the price of two signing rounds, and the scheme of Boneh, Chen and Datta~\cite{boneh2026synchronous} needs a trusted setup. Monotone-policy aggregate signatures~\cite{brodsky2024monotone} achieve everything, but only asymptotically.  Compact certificates~\cite{micali2021compact,pqvault2026} sample $k(T)$ signatures, fix the threshold when the certificate is made, and grow with $T$; the ML-DSA certificate of PQ-Vault is 0.8\,MB for $2^{16}$ validators.

Our starting point is the observation that, in Lemur, only one step actually needs the key list: computing the aggregate key $c^*=\sum_ib_ir_ic_i$, where the $r_i\in\mathcal{T}_{\alpha_w}$ are the rogue-key coefficients. We keep Lemur's signing and Lemur+'s opening proof as they are, and replace this step by a proof. The registry of keys and stakes is committed once per epoch as a matrix $K$. The aggregator publishes the bitmap $b$, the weight $W$ and $c^*$, and proves against the commitment $\CReg$ that $\langle c^*,\rho\rangle+\gamma W$, for verifier challenges $\rho$ and $\gamma$, equals a certain sum over the registry. This is done with a sumcheck~\cite{lund1992sumcheck} over the registry index space, which leaves a single multilinear evaluation of the committed $K$; lattice polynomial commitments such as Greyhound~\cite{nguyen2024greyhound} and its sumcheck-aided relatives~\cite{kuriyama2025salsaa} support such evaluations with square-root-size verification. What remains for the verifier is to evaluate the multilinear extension of the public coefficient tensor at the sumcheck point, and a correlation precomputation (\cref{lem:fastx}) does this in $O(N\alpha_w)$ field operations.

We arrived at the sumcheck after measuring two simpler designs, neither of which scales. Proving the registry opening directly inside one LaBRADOR statement makes verification linear in the size of the registry (4.2\,s at $2^{25}$ coefficients). Placing the validators along one dimension of a Greyhound evaluation is also linear in $N$ (0.61\,s at $N=2^{13}$), and Greyhound's parameter search fails altogether at $N=2^{15}$ (\cref{sec:bench}). The sumcheck brings back a balanced evaluation.

\paragraph*{Contributions}
We define weighted multi-threshold unforgeability with a registry, in a slot-fresh and an equivocation variant (\cref{sec:model}), and give a construction whose verifier runs in time $O(N\alpha_w)$ with $O(1)$ state (\cref{sec:construction}). In \cref{sec:security} we prove security against slot-fresh forgeries in the plain public-key model; against equivocation forgeries in the plain public-key model, under a two-hint variant of Dual Hint-MLWE that we reduce to MLWE (\cref{thm:dh2mlwe}), with widths that fit the 32-bit proof modulus for $N=2^{10}$; and against equivocation forgeries under registered keys, from the EUF-RK security of Lemur's one-time signature. The reductions are far from tight: for 128-bit security the underlying problems would need advantage between $2^{-163}$ and $2^{-562}$ (\cref{tab:loss}). Like Lemur, we therefore set parameters heuristically, at 128-bit core-SVP, rather than from the bounds, and the results rest on stated assumptions about the proof systems and the registration check (\cref{rem:status}).  Along the way we state explicitly the assumptions our reductions use: a kernel condition with two hash vectors, a computational assumption for the masking step, and both hypotheses of Peikert's convolution theorem.{} Finally, we implement the scheme end to end, measure it, and compare it with related work (\cref{sec:bench,sec:comparison}).

\paragraph*{Relation to \ifanon compact-certificate schemes\else our prior work\fi}
 PQ-Vault~\cite{pqvault2026} uses{} compact certificates: a Fiat--Shamir sample of $k(T)$ signatures, statistically sound, with size growing with $T$. Here the proofs are algebraic, independent of $T$, and rest on MSIS/MLWE. The only shared element is the multi-threshold interface of~\cite{das2023threshold}.

\section{Preliminaries}\label{sec:prelim}

\paragraph*{Notation}
$\R=\Z[X]/(X^d+1)$ with $d$ a power of two, and $\Rq=\R/q\R$. $\mathcal{T}_\alpha$ is the set of ternary polynomials with $\alpha$ non-zero coefficients, $\mathcal{W}=\mathcal{T}_{\alpha_w}$ with $\alpha_w=23$ ($|\mathcal{W}|\approx2^{131.1}$ at $d=256$), and $\mathcal{W}'=\{r-r':r\ne r'\in\mathcal{W}\}$. $\mathrm{Rot}(r)\in\Z_q^{d\times d}$ is the negacyclic multiplication matrix. $q=2^{32}-99$ is the modulus of Lemur+ and of the LaBRADOR/Greyhound code. For $\zeta\in\Z_q^\ell$, $\eqf(\zeta,\cdot)$ is the multilinear equality polynomial on $\{0,1\}^\ell$. A slot is $t\in[2^\tau]$. As in Lemur, Gaussian widths are parameters $s$ with $\rho_s(x)=e^{-\pi\|x\|^2/s^2}$ (standard deviation $s/\sqrt{2\pi}$), $D_{c+\Lambda,\sqrt{C},\mu}$ is the discrete Gaussian on the coset $c+\Lambda$ with shape $C$ and centre $\mu$ (centre $0$ if omitted), and $\eta_\varepsilon$ is the smoothing parameter. For $f\in\R$ and a root $\xi$ of $X^d+1$ we write $f(\xi)$; the spectral norm of a matrix over $\R$ is $\max_\xi$ of the spectral norm of its evaluation at $\xi$.

\paragraph*{KOTS and HVC (Lemur)}
A one-time public key is $\mathsf{opk}=SA$ with $A=[I_n;A_2]$ and $S\leftarrow D_{\R^{k\times m},\alpha}$, and the signature on $\mu$ is $z^\top=h_\mu^\top S$. Lemur hashes the message to $h_\mu=[1;H(\mu)]$ with $H(\mu)\in\mathcal{T}_{\alpha_H}^{k-1}$. We instead use the \emph{pivot hash} $h_\mu=[1;X^{e};X^{2e};h'_\mu]$, where $(e,h'_\mu)=H(\mu)\in\Z_{2d}\times\mathcal{T}_{\alpha_H}^{k-3}$. The tail is \emph{capped}: $H$ re-hashes with a counter until $\max_\xi\|h'_\mu(\xi)\|_2\le b_h$. Throughout we fix $k=6$, $d=256$, $\alpha_H=14$ and $b_h=10$; the kernel bases of \cref{lem:kbasis} and their bounds are proved for these values only. A fraction $p_c\approx0.038$ of uniform tails passes the cap (in 20\,000 samples; an independent run of the same size gave 0.0395), at a cost of about 26 hash evaluations and FFTs per message. With $M=|\mathcal{T}_{\alpha_H}|$, $M^3\approx2^{267.4}$, so the accepted tails number $A_c=p_cM^3\approx2^{262.7}$, and the capped hash has $D_h=2d\,A_c\approx2^{271.7}$ possible values. These counts are empirical; a proven $A_c\ge2^{256}$ would need $p_c\ge2^{-11.4}$. In the security analysis we model $H$ as an ideal random oracle with uniform output on this capped set. The two monomial entries have $\ell_1$-norm 1, so they do not increase the signing cost or the norms; together with the cap they give the short, invertible kernel bases of \cref{lem:kbasis}. Verification checks $z^\top A=h_\mu^\top\mathsf{opk}$ together with a norm bound, and the three verifiers $\iVrfy$, $\sVrfy$ and $\wVrfy$ differ only in that bound, which increases from one to the next. Homomorphism is probabilistic and robust, as in~\cite{lemur2026}.

In the EUF-RK game (Lemur, Fig.~2; we cite ePrint 2026/1161~\cite{lemur2026}) the adversary may ask for one signature per key and must output $\sigma^*$ with $\wVrfy(w^*\mathsf{opk}_{i^*},\mu^*,\sigma^*)=1$ for some unqueried $\mu^*$ and some $w^*\in\mathcal{W}'$; we write EUF-RK$[\mathcal{V}]$ when $w^*$ is restricted to $\mathcal{V}$. The HVC is position binding under MSIS. Lemur+'s HVC-SOP replaces the HVC opening by a LaBRADOR proof $\pi_{\mathsf{sig}}$ that $c^*$ opens at $t$ to some $\mathsf{opk}^*$ under which the KOTS check passes, with knowledge error $\varepsilon_{\mathsf{sop}}$.

\paragraph*{Registry commitment}
$\PCS$ is a lattice polynomial commitment to the multilinear extension $\tilde K$ of a table $K\in\Z_q^{2^{\ell}}$. It has binding, and knowledge-sound proofs for a batch of $e$ evaluation claims $\tilde K(\zeta^{(1)})=y_1,\dots,\tilde K(\zeta^{(e)})=y_e$ with $\zeta^{(j)}\in\Z_q^\ell$, with knowledge error $\varepsilon_{\mathsf{pcs}}$. Greyhound evaluates at tensor-structured points; $\eqf(\zeta,\cdot)$ is a tensor product of 2-vectors, so the same balanced layout applies. We extended the Greyhound code to $e$ points. The prover sends one row combination $w_j=a_j^\top M$ per point; the amortization constraint uses $\sum_j\beta_ja_j$; and the final check is $\sum_j\gamma_j\langle w_j,b_j\rangle=\sum_j\gamma_jy_j$. We checked the reduced relation directly: it holds for correct values and fails for a perturbed $y_j$.

\paragraph*{Sumcheck}
For $g=\tilde X\cdot\tilde K$ (a product of two multilinears in $\ell$ variables), the sumcheck protocol~\cite{lund1992sumcheck} proves $\sum_{y\in\{0,1\}^\ell}g(y)=s$ and reduces it to one evaluation at a random point. Over $\Z_q$ with $q\approx2^{32}$, one run has round error $2/q$. Running several copies in parallel does \emph{not} reduce the round-by-round error, which is what governs Fiat--Shamir, because a prover can fix one copy per round by grinding (\cref{rem:fsfield}). We therefore draw challenges from a set $\mathcal{V}\subset\mathcal{S}$ of size $q^8$ inside the ring $\mathcal{S}$, with round error $2/q^8$ and Fiat--Shamir cost at most $q_H\ell'\cdot2/q^8$ (\cref{sec:construction}). The sumcheck ends in one ring-valued evaluation point.

\paragraph*{General forking lemma~\cite{bellare2006plainpk}}
$\mathsf{acc}\le q/|\mathcal{H}|+\sqrt{q\cdot\mathsf{frk}}$; as in Lemur+, we fork on one coordinate of a vector-valued oracle answer.

\section{Model}\label{sec:model}

\begin{definition}[Syntax and correctness]
\begin{itemize}[leftmargin=*]
\item $\Setup$, $\KGen$, $\Sign$ and $\iVrfy$ are as in Lemur.
\item $\CReg\leftarrow\PCS.\Com(\Reg)$ for $\Reg=((\mathsf{pk}_i,w_i))_{i\le N}$. The commitment is deterministic and computed by the chain each epoch.
\item $\Sigma\leftarrow\Agg(\Reg,t,\mu,\{(i,\sigma_i)\})$ carries a weight $W(\Sigma)$.
\item $\Verify(\CReg,t,\mu,T,\Sigma)\in\{0,1\}$.
\end{itemize}
Correctness: honest aggregates verify for every $T\le W(\Sigma)=\sum_{i\in S}w_i$, except with probability $\varepsilon_{\mathsf{cor}}$.
\end{definition}

\begin{definition}[Weighted multi-threshold unforgeability]\label{def:euf}
Game $\mathsf{G}^{\star,\diamond}$, for $\star\in\{\mathsf{slot},\mathsf{eq}\}$ and $\diamond\in\{\mathsf{plain},\mathsf{reg}\}$:
\begin{enumerate}[leftmargin=*]
\item The challenger generates $n_h$ honest keys.
\item $\mathcal{A}$ outputs a registry with honest entries (each honest key at most once) and adversarial entries. For $\diamond=\mathsf{reg}$, $\mathcal{A}$ also outputs the secret key of every adversarial entry, and the challenger accepts the registry only if each such key satisfies the registration predicate $\Pi_{\mathsf{reg}}$ (\cref{def:reg}). All weights must lie in $\{0,\dots,w_{\max}\}$.
\item $\mathcal{A}$ may query $\mathsf{OSign}(j,t,\mu)$, at most once per honest key and slot.
\item $\mathcal{A}$ outputs $(t^*,\mu^*,T^*,\Sigma^*)$.
\end{enumerate}
An honest entry is \emph{used} if it signed $(t^*,\mu^*)$ (for $\mathsf{eq}$) or anything at $t^*$ (for $\mathsf{slot}$). $\mathcal{A}$ wins if $\Verify$ accepts and $T^*>\Wadv+\WQ^\star$, where $\Wadv$ is the adversarial stake and $\WQ^\star$ the stake of used entries.
\end{definition}

\paragraph*{Query budgets}
We count oracle queries separately: $q_{\mathsf{agg}}$ to $\Hagg$, $q_{\mathsf{msg}}$ to the message hash $H$ (including the queries that $\mathsf{OSign}$ and $\Verify$ make on $\mathcal{A}$'s behalf), $q_{\mathsf{sign}}$ signing queries, and $q_{\mathsf{fs}}$ to the Fiat--Shamir oracle of the claim and the sumcheck; the knowledge errors $\varepsilon_{\mathsf{pcs}}$ and $\varepsilon_{\mathsf{sop}}$ include the budgets of Greyhound's and LaBRADOR's own oracles. Reductions that rewind or fork count the queries of all runs. Where a single number is convenient, $q_H$ bounds all of them; \cref{tab:loss} uses $q_H=2^{64}$.

The $\mathsf{eq}$ variant rules out certificates for a block that conflicts with what honest validators signed at the same slot. Lemur's game is of this type and Lemur+'s is of type $\mathsf{slot}$. Copying an honest key into an adversarial entry gains nothing, since that entry's stake counts in $\Wadv$.

\section{The Scheme $\Scheme$}\label{sec:construction}

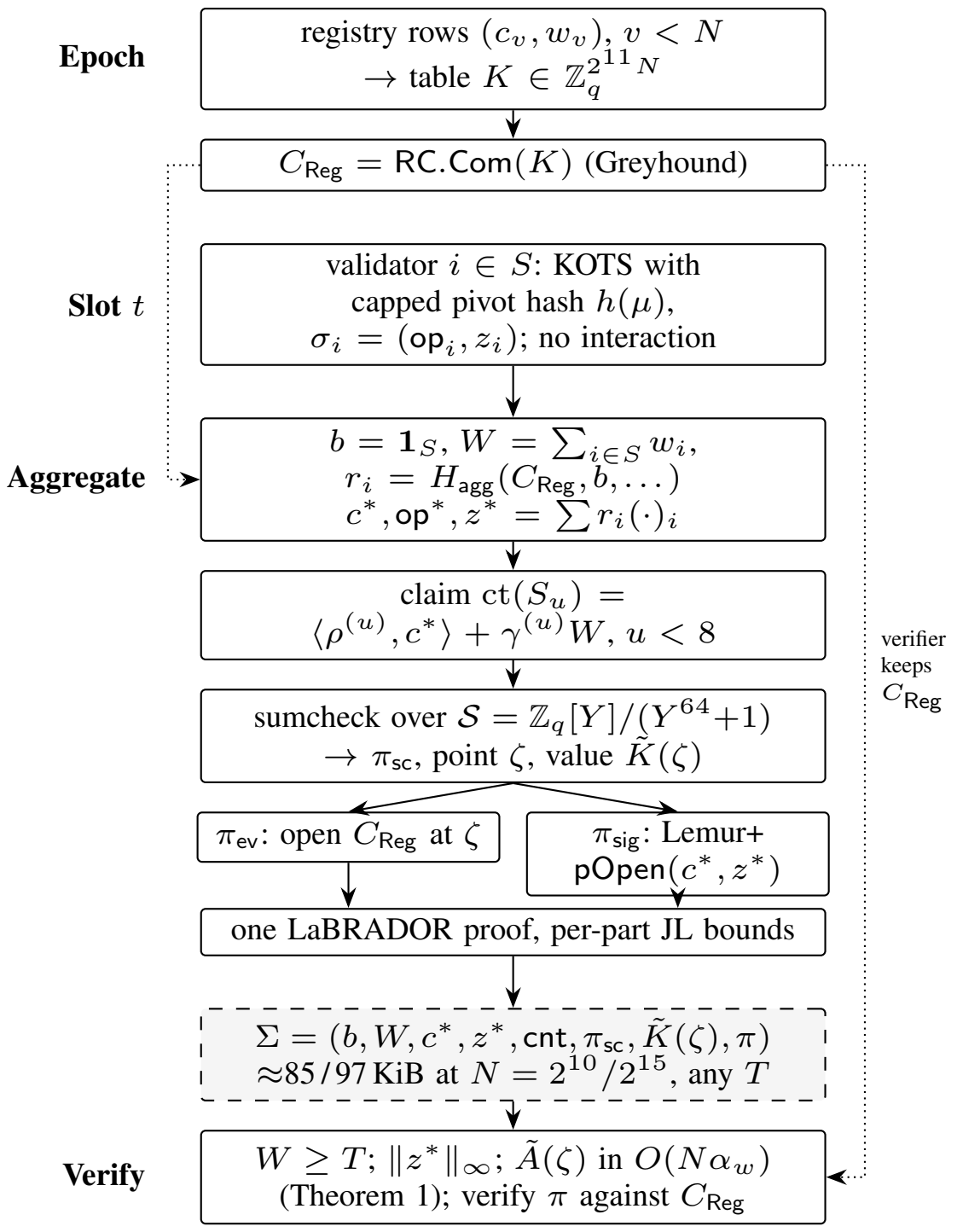
\begin{figure}[t]
\centering
\begin{tikzpicture}[
  font=\scriptsize, node distance=2.2mm and 2mm, every node/.append style={execute at begin node={\thickmuskip=4mu plus 1mu\medmuskip=3mu plus 1mu\thinmuskip=2mu}}, >={Stealth[length=1.6mm]},
  box/.style={draw, rounded corners=1pt, align=center, inner sep=2pt, text width=#1},
  box/.default=4.7cm,
  outbox/.style={draw, dashed, rounded corners=1pt, align=center, inner sep=2pt, fill=black!4},
  ph/.style={font=\scriptsize\bfseries, anchor=west, text width=1.2cm},
]
\node[box] (reg) {registry rows $(c_v,w_v)$, $v<N$\\ $\to$ table $K\in\Z_q^{2^{11}N}$};
\node[box, below=of reg] (com) {$\CReg=\PCS.\Com(K)$ (Greyhound)};
\node[box, below=4mm of com] (sig) {validator $i\in S$: KOTS with capped pivot hash $h(\mu)$,\\ $\sigma_i=(\mathsf{op}_i,z_i)$; no interaction};
\node[box, below=4mm of sig] (agg) {$b=\mathbf{1}_S$, $W=\sum_{i\in S}w_i$, $r_i=\Hagg(\CReg,b,\dots)$\\ $c^*,\mathsf{op}^*,z^*=\sum r_i(\cdot)_i$};
\node[box, below=of agg] (claim) {claim $\mathrm{ct}(S_u)=\langle\rho^{(u)},c^*\rangle+\gamma^{(u)}W$, $u<8$};
\node[box, below=of claim] (sc) {sumcheck over $\mathcal{S}=\Z_q[Y]/(Y^{64}{+}1)$\\ $\to\pi_{\mathsf{sc}}$, point $\zeta$, value $\tilde K(\zeta)$};
\node[box=2.2cm, below left=of sc.south, xshift=1mm] (ev) {$\pi_{\mathsf{ev}}$: open $\CReg$ at $\zeta$};
\node[box=2.2cm, below right=of sc.south, xshift=-1mm] (ps) {$\pi_{\mathsf{sig}}$: Lemur+ $\mathsf{pOpen}(c^*,z^*)$};
\node[box, below=of $(ev.south)!0.5!(ps.south)$] (mg) {one LaBRADOR proof, per-part JL bounds};
\node[outbox, text width=4.7cm, below=4mm of mg] (sigma) {$\Sigma=(b,W,c^*,z^*,\mathsf{cnt},\pi_{\mathsf{sc}},\tilde K(\zeta),\pi)$\\ $\approx$85\,/\,97\,KiB at $N=2^{10}/2^{15}$, any $T$};
\node[box, below=of sigma] (ver) {$W\ge T$; $\|z^*\|_\infty$; $\tilde A(\zeta)$ in $O(N\alpha_w)$ (\cref{lem:fastx}); verify $\pi$ against $\CReg$};
\draw[->] (reg)--(com); \draw[->] (sig)--(agg); \draw[->] (agg)--(claim); \draw[->] (claim)--(sc);
\draw[->] (sc.south) -- (ev.north); \draw[->] (sc.south) -- (ps.north);
\draw[->] (ev.south)--(ev.south|-mg.north); \draw[->] (ps.south)--(ps.south|-mg.north);
\draw[->] (mg)--(sigma); \draw[->] (sigma)--(ver);
\draw[->, densely dotted] (com.east) -- ++(3mm,0) |- (ver.east) node[pos=0.25, right, align=left, text width=0.7cm, font=\tiny]{verifier keeps $\CReg$};
\draw[->, densely dotted] (com.west) -- ++(-2.5mm,0) |- (agg.west);
\foreach \n/\t in {reg/{Epoch}, sig/{Slot $t$}, agg/{Aggregate}, ver/{Verify}}
  \node[ph, left=3mm of \n.west, anchor=east, text width=1.15cm, align=right] {\t};
\end{tikzpicture}
\caption{Pipeline of $\Scheme$. Once per epoch the registry is committed; in each slot validators sign independently; the aggregator links $(c^*,W)$ to $\CReg$ by a ring sumcheck that ends in one evaluation of $\CReg$, which is proved together with Lemur+'s opening in a single LaBRADOR proof. Verification needs only $\CReg$, the bitmap and $T$.}
\label{fig:pipeline}
\end{figure}

\cref{fig:pipeline} shows the data flow; the rest of this section fills in each step.

\paragraph*{Registry layout}
Key $c_v\in\Rq^\omega$ ($d=256$; Lemur+'s HVC sets $\omega\in\{5,6\}$ at our targets) and stake $w_v$ form row $v$. Index the table by $(v,j,l)$ with $v<N$, $j<8$ (key blocks $j<\omega$, stake block $j=\omega$, zero padding; any $\omega\le7$ fits) and $l<d$. Then $K$ has $2^\ell=8dN=2^{11}N$ entries, and $\CReg=\PCS.\Com(K)$. Stakes are integers $w_v\in\{0,\dots,w_{\max}\}$, the bitmap is $b\in\{0,1\}^N$, and we require $N_{\max}w_{\max}<q/2$, so that a total stake in $[0,N_{\max}w_{\max}]$ is determined by its residue mod $q$; for Ethereum, whose maximum effective balance has been 2048\,ETH since EIP-7251, we count stake in whole ETH and clip it at $w_{\max}=2047$, an under-count of at most 1\,ETH (0.05\%) for validators at the cap; then $N_{\max}w_{\max}=2^{20}\cdot2047<q/2$. A registry that violates these bounds is rejected when it is committed. $T$ and $W$ are parsed as unsigned integers in $[0,q)$, $b$ must decode to exactly $N$ bits, and the statement binds $N$, $\omega$ and the zero padding of $K$ to a power of two.

\paragraph*{The claim}
Let $x_v=b_vr_v$ with $r_v=\Hagg(\CReg,b,t,\mu,\mathsf{cnt},v)\in\mathcal{W}$. Given challenges $\rho\in\Z_q^{\omega\times d}$ and $\gamma\in\Z_q$, derived by Fiat--Shamir after $(b,W,c^*)$ (eight independent pairs $(\rho^{(u)},\gamma^{(u)})_{u<8}$ from \emph{one} hash query; see \cref{rem:fsfield}),
\begin{multline*}
\textstyle\sum_{j<\omega}\langle\rho_j,c^*_j\rangle+\gamma W=\sum_{(v,j,l)}X_{v,j,l}K_{v,j,l},\\
X_{v,j,\cdot}=\begin{cases}b_v\,\mathrm{Rot}(r_v)^\top\rho_j & j<\omega,\\ \gamma b_v\,e_0 & j=\omega,\\ 0&\text{else,}\end{cases}
\end{multline*}
where $e_0$ selects the constant coefficient. This holds because $c^*_j=\sum_vb_vr_vc_{v,j}$ and $\mathrm{coef}(r\cdot c)=\mathrm{Rot}(r)\,\mathrm{coef}(c)$.

\paragraph*{Ring-valued sumcheck}
Checking the claim with several parallel sumchecks over $\Z_q$ would be unsound under Fiat--Shamir (\cref{rem:fsfield}). We therefore run a single sumcheck over the ring that Greyhound already uses (it is implemented in \cref{sec:bench}; see \cref{tab:e2e}).

Let $\mathcal{S}=\Z_q[Y]/(Y^{64}+1)$. Since $q\equiv29\pmod{128}$ and 29 has order 32 in $(\Z/128)^\times$, the polynomial $Y^{64}+1$ splits as $f_1f_2$ with $f_1,f_2$ irreducible of degree 32, and $\mathcal{S}\cong\mathbb{F}_{q^{32}}\times\mathbb{F}_{q^{32}}$. Our challenges come from $\mathcal{V}=\{\sum_{i<8}c_iY^i:c_i\in\Z_q\}$, a set of size $q^8\approx2^{256}$. A nonzero polynomial of degree below 32 is divisible by neither $f_i$ and is therefore a unit, so distinct elements of $\mathcal{V}$ differ by units and $\mathcal{V}$ embeds into both factors. (An embedded copy of $\mathbb{F}_{q^8}$ would also work, but $\mathcal{V}$ needs no factorization, and multiplying by a challenge costs $8\times64$ rather than $64\times64$ products.)

To move between the table and the ring, we split it into Greyhound's chunks: an index $y=(p,c)$ consists of the index $p$ of a degree-64 polynomial ($\ell'=\ell-6$ bits) and a coefficient position $c$. Writing $K_p,X^{(u)}_p\in\mathcal{S}$ for the chunks and $\sigma$ for the automorphism $Y\mapsto Y^{-1}$, we have $\sum_yX^{(u)}_yK_y=\mathrm{ct}\big(\sum_p\sigma(X^{(u)}_p)K_p\big)$, where $\mathrm{ct}$ is the constant term.

The protocol:
\begin{enumerate}[leftmargin=*]
\item The aggregator sends $S_u=\sum_p\sigma(X^{(u)}_p)K_p\in\mathcal{S}$ for $u<8$. The verifier checks $\mathrm{ct}(S_u)=\langle\rho^{(u)},c^*\rangle+\gamma^{(u)}W$.
\item Fiat--Shamir gives $\lambda\in\mathcal{V}^8$. Set $A_p=\sum_u\lambda_u\sigma(X^{(u)}_p)$ and $S=\sum_u\lambda_uS_u$.
\item Run a sumcheck over $\mathcal{S}$ for $\sum_p\tilde A(p)\tilde K(p)=S$, with challenges $\zeta_i\in\mathcal{V}$. Each round sends two elements of $\mathcal{S}$.
\item At the end, the verifier computes $\tilde A(\zeta)$ itself (\cref{lem:fastx}, applied to the combination over $t$), and the aggregator proves $\tilde K(\zeta)\in\mathcal{S}$ with \emph{one} Greyhound evaluation. Its middle and outer tensor weights $\eqf(\zeta,\cdot)$ are ring elements, i.e.\ ordinary $\mathcal{S}$-linear constraints for LaBRADOR.
\end{enumerate}
Size: $8+2\ell'+1$ elements of $\mathcal{S}$ (256\,B each), i.e.\ 10.0, 12.5 and 15.1\,KB for $N=2^{10},2^{15},2^{20}$.

\begin{remark}[Why parallel sumchecks over a 32-bit field are not enough]\label{rem:fsfield}
A tempting alternative is to check the claim with several, say five, parallel sumchecks over $\Z_q$ with $q\approx2^{32}$, and to bound the error by $q_H\ell(2/q)^5$. Under Fiat--Shamir this bound is wrong. An aggregator with a false $(c^*,W)$, for instance an inflated weight, can grind the first round of the first copy: it varies its round polynomial until the hash lands on one of the at most two roots of the difference with the true polynomial, which happens with probability $2/q$ per query. From then on that copy is consistent with the truth and can be run honestly. Doing this for one copy per round costs about $5\cdot2^{31}\approx2^{33}$ hashes in total. The underlying reason is that parallel repetition does not amplify round-by-round soundness, and round-by-round soundness is what Fiat--Shamir preserves. A multi-point Greyhound batching with one $\Z_q$ coefficient per point has the same weakness, since a wrong $y_p$ survives a query with probability $1/q$.

For this reason every soundness-carrying challenge in our protocol comes from a set of size at least $q^8\approx2^{256}$: the eight claim copies are derived from a single query, they are combined with $\lambda$ from $\mathcal{V}$, the sumcheck challenges lie in $\mathcal{V}\subset\mathcal{S}$, and a single Greyhound point removes the need for batching. The price is 9--14\,KB of extra proof, because the round messages are elements of $\mathcal{S}$ rather than of $\Z_q$. Upstream LaBRADOR handles its own $\Z_q$ constraints with four parallel lifts in one round, i.e.\ $q^{-4}\approx2^{-128}$ per query, so its grinding margin is $q_H\cdot2^{-128}$; we inherit this design choice of the library.
\end{remark}

\emph{Computing $S_u$.} The prover does not need a pass over the table per copy. With $M_{j,h,k}=\sum_vb_vr_{v,k}K_{v,j,h}$ (the aggregated key chunks; $h<4$ indexes the 64-chunks of a degree-256 key polynomial), $S_u=\sum_{j,h,k}\sigma(\mathrm{chunk}_h(\mathrm{Rot}(X^k)^\top\rho^{(u)}_j))\,M_{j,h,k}+\gamma^{(u)}\sum_vb_vK_{v,\omega,0}$, i.e.\ $4\omega\cdot256$ products in $\mathcal{S}$ per copy, independent of $N$.

\emph{The one-point ring opening.} Greyhound's middle and outer weights become $\eqf(\zeta_{\mathrm{mid}},\cdot),\eqf(\zeta_{\mathrm{out}},\cdot)\in\mathcal{S}$; the row combination $w_i=\sum_j\eqf(\zeta_{\mathrm{mid}},j)s_{ij}$ and the amortization constraint are $\mathcal{S}$-linear, and the final check $\sum_i\eqf(\zeta_{\mathrm{out}},i)w_i=y$ is a degree-1 ring constraint. The coefficient-level $\sigma$ trick of the scalar version is no longer needed, and the statement has \emph{no} constant-term constraint, which matters because the reference library mishandles such constraints (\appref{rem:labbug}). $(\zeta,y)$ is hashed into Greyhound's transcript.

\emph{The extracted relation.} The preliminaries describe $\PCS$ for a scalar table and scalar points; here is how the implemented object maps onto it. The table $K\in\Z_q^{2^\ell}$ is packed into $2^{\ell'}$ chunks $K_p\in\mathcal{S}$ of 64 coefficients, and Greyhound commits to the vector $(K_p)_p$ exactly as to a polynomial with coefficients in $\mathcal{S}$: inner Ajtai commitments to the base-$b$ digits of the rows of the matrix of chunks, and an outer commitment to the digits of the inner ones. Greyhound's linear-relation protocol already allows arbitrary weights in $\mathcal{S}$~\cite{nguyen2024greyhound}, so a ring-valued $\zeta$ needs no new protocol. Its extractor returns digit vectors that satisfy the commitment equations and the norm bound $\beta_{\mathsf{ev}}$ up to Greyhound's slack, and whose recomposed chunks $K'_p$ satisfy $\sum_p\eqf(\zeta,p)K'_p=y$ in $\mathcal{S}$. Binding at that norm (MSIS for the inner and outer ranks chosen by Greyhound's parameter search) gives $K'=K$, the committed registry; this is $\Adv^{\mathsf{bind}}_{\PCS}$ in \cref{lem:extract}, and $\varepsilon_{\mathsf{pcs}}$ is Greyhound's knowledge error for these parameters. The identity $\sum_yX_yK_y=\mathrm{ct}\big(\sum_p\sigma(X_p)K_p\big)$ then connects the scalar claim to the ring statement. The binding step needs the norm bound of the Greyhound part itself, which is why the merged proof checks each part's norm separately (\cref{rem:mergenorm}).

\begin{lemma}[Fast evaluation of $\tilde X$]\label{lem:fastx}
Write $\zeta=(\zeta_v,\zeta_j,\zeta_l)$, $e=(\eqf(\zeta_l,l))_{l<d}$, and
\[
C'_k=\textstyle\sum_{j<\omega}\eqf(\zeta_j,j)\,\langle\rho_j,X^k\cdot e\rangle\quad(k<d),
\]
where $X^k\cdot e$ is the negacyclic shift. Then
\[
\tilde X(\zeta)=\sum_{v:b_v=1}\eqf(\zeta_v,v)\Big(\sum_{k:r_{v,k}\neq0}r_{v,k}C'_k+\gamma\,\eqf(\zeta_j,\omega)\,e_0\Big).
\]
Computing $C'$ costs $O(\omega d^2)$ (or $O(\omega d\log d)$ with an FFT), once. Each signer then costs $\alpha_w+1$ operations, so the total is $O(\omega d^2+N\alpha_w)$ operations in $\Z_q$ per copy. The ring-valued version is the same computation with $C'_k\in\mathcal{S}$, the chunk index taking the role of $\zeta_l$'s high bits, and the eight copies combined by $\lambda$ before the per-signer loop. It costs $\alpha_w$ additions in $\mathcal{S}$, i.e.\ $64\alpha_w$ additions in $\Z_q$, per signer. The weights $\eqf(\zeta_v,v)$ are not formed per signer: we split $v=(v_{\mathrm{hi}},v_{\mathrm{lo}})$, accumulate $\pm\eqf(\zeta_{\mathrm{lo}},v_{\mathrm{lo}})$ per $k$ within each block of $v_{\mathrm{hi}}$, and multiply by $\eqf(\zeta_{\mathrm{hi}},v_{\mathrm{hi}})$ once per block and $k$. With $|v_{\mathrm{lo}}|=\lfloor(\log N+8)/2\rfloor$ bits this is $O(\sqrt{2^8N})$ ring products. Measured: 0.04, 0.08 and 0.74\,s for $N=2^{10},2^{15},2^{20}$ (\cref{tab:e2e}).
\end{lemma}
\begin{proof}
By multilinearity, $\tilde X(\zeta)=\sum_{v,j,l}\eqf(\zeta_v,v)\eqf(\zeta_j,j)\eqf(\zeta_l,l)X_{v,j,l}$. For $j<\omega$, $\sum_l e_l(\mathrm{Rot}(r_v)^\top\rho_j)_l=\rho_j^\top\mathrm{Rot}(r_v)e=\sum_kr_{v,k}\rho_j^\top(X^k\cdot e)$, since $\mathrm{Rot}(r)=\sum_kr_k\mathrm{Rot}(X^k)$. Summing over $j$ with weights $\eqf(\zeta_j,j)$ gives $\sum_kr_{v,k}C'_k$. The stake block contributes $\gamma b_v\eqf(\zeta_j,\omega)e_0$, where $e_0$ is $e$ at the constant coefficient. We checked both identities numerically (\texttt{bench/check\_xtilde.py}).
\end{proof}

\begin{algorithm}[t]
\caption{$\Scheme$: aggregation and verification}\label{alg:scheme}
\begin{algorithmic}[1]
\Function{Aggregate}{$\Reg,t,\mu,\{(i,\sigma_i)\}_{i\in S}$}
  \State keep valid $\sigma_i=(\mathsf{op}_i,z_i)$; $b\gets\mathbb{1}_S$; $W\gets\sum_{i\in S}w_i$
  \State Lemur loop over $\mathsf{cnt}$: $r_i\gets\Hagg(\CReg,b,t,\mu,\mathsf{cnt},i)$,
  \Statex \hspace{\algorithmicindent}$c^*\gets\sum r_ic_i$, $\mathsf{op}^*\gets\sum r_i\mathsf{op}_i$, $z^*\gets\sum r_iz_i$, until valid
  \State $(\rho^{(u)},\gamma^{(u)})_{u<8}\gets H(\CReg,b,W,c^*,t,\mu,\mathsf{cnt})$; send $(S_u)_{u<8}$; $\lambda\gets H(\cdot,S)$
  \State $\pi_{\mathsf{sc}},\zeta\gets$ sumcheck over $\mathcal{S}$ for $\sum_p\tilde A\tilde K=\sum_u\lambda_uS_u$, challenges in $\mathcal{V}$
  \State $\pi\gets\mathsf{MergedProve}$: $\PCS.\mathsf{Eval}(\CReg,\zeta,\tilde K(\zeta))$ $\wedge$
  \Statex \hspace{\algorithmicindent}Lemur+ $\mathsf{pOpen}(c^*,t,\mu,z^*;\mathsf{op}^*)$; salt $\mathsf{s}$ on retry
  \State \Return $(b,W,c^*,z^*,\mathsf{cnt},\pi_{\mathsf{sc}},\tilde K(\zeta),\pi,\mathsf{s})$
\EndFunction
\Statex
\Function{Verify}{$\CReg,t,\mu,T,\Sigma$}
  \State reject if $W<T$, $W>N_{\max}w_{\max}$ or $\|z^*\|_\infty>\beta_\sigma$; recompute $r$, $\rho$, $\gamma$
  \State check $\mathrm{ct}(S_u)$ and $\pi_{\mathsf{sc}}$; compute $\tilde A(\zeta)$ by \cref{lem:fastx}; check the last round against $\tilde A(\zeta)\tilde K(\zeta)$
  \State \Return $\mathsf{MergedVrfy}(\CReg,\zeta,\tilde K(\zeta);c^*,t,\mu,z^*;\mathsf{s},\pi)$
\EndFunction
\end{algorithmic}
\end{algorithm}

\paragraph*{Transcript}
Every hash is domain-separated and takes the full public statement $(\CReg,N,\omega,t,\mu,\mathsf{cnt},b,W,c^*)$ as a prefix; $\pi_{\mathsf{sc}}$ consists of the eight $S_u$, the $2\ell'$ round messages and $\tilde K(\zeta)$. $\mathsf{MergedProve}$ and $\mathsf{MergedVrfy}$ are the merged LaBRADOR prover and verifier of \cref{sec:bench}, whose digest includes both statements and the salt $\mathsf{s}$. Running $\PCS.\mathsf{Eval}$ and Lemur+'s $\mathsf{pOpen}$ separately, and verifying with $\PCS.\mathsf{VerEval}\wedge\pVrfy$, is a reference variant with larger aggregates (\cref{tab:merge}).

\paragraph*{Rogue-key coefficients}
$(\CReg,b)$ determines Lemur's list $P$, so hashing it plays Lemur's role. The signer bitmap is public, as participation bits already are in PoS.

\section{Security}\label{sec:security}

\subsection{Assumptions}\label{sec:assump}
Throughout, the KOTS modulus $q'$ is a prime with $q'\equiv2\nu+1\pmod{4\nu}$ for a power of two $2\le\nu\le d$ and $2\sqrt\nu<q'^{1/\nu}$. Then $X^d+1$ splits into $\nu$ irreducible factors modulo $q'$, and every $y\in\R$ with $0<\|y\|_\infty<q'^{1/\nu}/\sqrt\nu$ is a unit in $\R_{q'}$~\cite{lyubashevsky2018short}. The native modulus $q'=2^{32}-99\equiv5\pmod 8$ has $\nu=2$; for the free moduli of \cref{tab:pivot} we take primes $\equiv5\pmod8$ of the listed size. (The case $\nu=1$ must be excluded: for $q'=3$ and $Y=X^{64}$, $Y^2+Y-1$ divides $X^{256}+1$ although its coefficients are $\pm1$.)

\begin{assumption}[Dual Hint-MLWE with $r$ hashes, DH$_r$]\label{ass:dh2}
Let $r\in\{2,3\}$, let $h_1,\dots,h_r$ be independent capped pivot hashes, with no condition on their exponents, $A=[I_n;A_2]$ and $S\leftarrow D_{\R^{k\times m},\alpha}$. Given $(A,h_1,\dots,h_r,h_1^\top S,\dots,h_{r-1}^\top S)$, it is hard to distinguish $SA$ from $(S+U)A$, where the columns of $U$ are uniform in the joint right kernel of $h_1^\top,\dots,h_r^\top$ modulo $q'$.
\end{assumption}
DH$_3$, with two hints, is what the forking proof of \cref{thm:eqplain} needs. DH$_2$, with one hint and a two-vector kernel, is what Lemur's own EUF-RK proof needs.

\begin{assumption}[Fresh-hint hardness, FH and FH$_1$]\label{ass:fh}
Let $h_1,h_2,h_3$ be independent capped pivot hashes (any exponents), $S\leftarrow D_{\R^{k\times m},\alpha}$, and $U$ uniform in their joint kernel modulo $q'$. Given $(A,(S+U)A,h_1,h_2,h_3,h_1^\top S,h_2^\top S)$, no PPT algorithm outputs a pair $(w,y)$ with $w\in\mathcal{W}'$ and $y=w\cdot h_3^\top S$ over $\R$, with non-negligible probability. FH$_1$ is the same statement with two hashes and the single hint $h_1^\top S$, the target being $h_2$; this is the case Lemur's EUF-RK needs.
\end{assumption}

\begin{assumption}[Knowledge soundness of the merged proof, MKS]\label{ass:mks}
The merged proof $\pi$ of \cref{alg:scheme} is a proof of knowledge, with knowledge error $\varepsilon_{\mathsf{pcs}}+\varepsilon_{\mathsf{sop}}$, for the conjunction of Greyhound's evaluation relation at norm $c_{\mathsf{ev}}\beta_{\mathsf{ev}}$ and Lemur+'s opening relation at norm $c_{\mathsf{sig}}\beta_{\mathsf{sig}}$, where $c_{\mathsf{ev}},c_{\mathsf{sig}}$ are the slack factors of the two projection checks (\cref{rem:mergenorm}). Its extractor is transcript-preserving: from an accepting execution it returns witnesses for the statement of that execution, and for the two main executions of a fork it returns witnesses for both, failing with probability at most $\varepsilon_{\mathsf{mx}}$ per execution; position binding of the HVC and binding of $\PCS$ hold at the extracted norms.
\end{assumption}
For two separate proofs, MKS follows from the knowledge soundness of Greyhound and of Lemur+'s HVC-SOP proof, except for the transcript-preserving extraction, which all forking-based proofs of this kind (including Lemur+'s) use. For the merged proof it is an assumption: the two projections remove the budget transfer of \cref{rem:mergenorm}, but we have not analysed the modified recursion, its slack factors or its joint failure probability.

\begin{definition}[Registration predicate]\label{def:reg}
In the registered-key games the challenger accepts an adversarial one-time secret $S$ only if $\Pi_{\mathsf{reg}}(S,\mathsf{opk})=1$, where $\Pi_{\mathsf{reg}}$ checks $\mathsf{opk}=SA$ and the HVC opening, and implies the following tail property: for every admissible capped hash $h$ and every set $S'$ of registered keys, $\big\|\sum_{i\in S'}r_ih^\top S_i\big\|_\infty\le\beta_{\mathsf{tl}}$ except with probability $\varepsilon_{\mathsf{tl}}$ over independent $r_i\leftarrow\mathcal{W}$.
\end{definition}
Honest Gaussian keys have this property for a suitable $\beta_{\mathsf{tl}}$ (Lemur's Lemma~B.2, via its Lemma~A.2). An entrywise size test does not imply it: since $\|h\|_1=3+3\alpha_H=45$, a column $s_i=L\,h_i(X^{-1})$ has $\|s\|_\infty=L$ and constant term $45L$ in $h^\top s$; with $L=\alpha$ this exceeds $\beta_z$. The checkable predicate $\|S\|_\infty\le\beta_S$ gives only the deterministic bound $45\beta_S$ per signature, about six times $\beta_z$ at $\alpha=1130$ for a $\beta_S$ that honest keys pass. An efficient predicate with the tail property is open; \cref{thm:eqreg,thm:eqregq} and \cref{cor:regqrom} are conditional on $\Pi_{\mathsf{reg}}$.

\subsection{Reductions to MLWE}\label{sec:reductions}
\paragraph*{Short kernel bases for every exponent pattern}
Write $h_i=[1;\theta_i;\theta_i^2;a_i]$ with $\theta_i=X^{e_i}$. For each pattern $P$ of exponents (D: all distinct; E2: exactly two equal; E3: all equal; and the two-hash patterns) we give an explicit basis $B_P$ of the kernel of $H^\top=[h_1\cdots h_r]^\top$; the constructions are in \cref{app:kernel}.

\begin{lemma}[Kernel bases]\label{lem:kbasis}
Let $q'$ be as above, and let $G_r$ be the event that the $r$ capped hashes are pairwise distinct and, in pattern E3, that $c=\delta_{12}\times\delta_{13}$ (\cref{app:kernel}) is nonzero modulo every prime factor of $q'$ in $\R$. On $G_r$, for every pattern:
\begin{enumerate}[label=(\alph*),leftmargin=*]
\item $H^\top B_P=0$, and $B_P$ has full column rank $k-r$;
\item $y\mapsto B_Py$ is a bijection from $\R_{q'}^{k-r}$ onto $\ker_{q'}(H^\top)$;
\item the spectral norm of $B_P$, and hence every column norm, is at most $\beta_P$, where $\beta_{\mathrm D}=\sqrt{3c_{\mathsf{adj}}^2b_h^2+27}$, $\beta_{\mathrm{E2}}=\sqrt{20b_h^4+16b_h^2+6}$, $\beta_{\mathrm{E3}}=\sqrt{b_h^6+9b_h^4+4}$, and, for two hashes, $\sqrt{8(1+b_h^2)+4}$ (distinct) and $\sqrt{b_h^4+4b_h^2+4}$ (equal). Here $c_{\mathsf{adj}}\le4.26$ bounds the spectral norm of $\mathrm{adj}(M^\top)(\xi)$ over all triples of distinct $512$-th roots of unity.
\end{enumerate}
With $b_h=10$, rounded up: $\beta_{\mathrm D}\le73.97$, $\beta_{\mathrm{E2}}\le449.01$, $\beta_{\mathrm{E3}}\le1044.04$, and 28.50 and 102 for two hashes. For independent capped hashes, $b_2=\Pr[\neg G_2]\le1/D_h$ and
\[
b_3=\Pr[\neg G_3]\le3/D_h+512^{-2}\min\{1,\nu M/(A_c-2)\}.
\]
\end{lemma}
The event $G_3$ cannot be dropped. For any accepted tail $a$, the hashes with a common exponent and tails $a,Xa,X^2a$ are capped (multiplication by $X$ does not change $|a(\xi)|$) and distinct, but $X^2a=(1+X)Xa-Xa$, so $c=0$ and the three hashes span a module of rank two; a tail of this kind with $\max_\xi\|a(\xi)\|^2\le80$ exists. For the native modulus every coordinate of $c$ has $\|\cdot\|_\infty\le84<q'^{1/2}/\sqrt2$, so $c\ne0$ already implies $G_3$, and $b_3\le2^{-190}$ with the empirical $A_c$.
\noindent The proof is in \cref{app:pf:lem:kbasis}.

\begin{theorem}[DH$_r$ from MLWE]\label{thm:dh2mlwe}
Under the conditions of \cref{lem:kbasis}, let $\varepsilon\in(0,1/2)$, $\eta_r=\eta_\varepsilon(\Z^{(k-r)d})$, let $\beta$ be the largest $\beta_P$ over the patterns with $r$ hashes, and suppose
\begin{gather*}
\text{(i)}\quad\alpha^2-\alpha_0^2\beta^2\ \ge\ \beta^2\cdot\tfrac{1}{\pi}\ln\!\big(2(k-r)d(1+1/\varepsilon)+4\big),\\
\text{(ii)}\quad\alpha_0^2\big(1-\alpha_0^2\beta^2/\alpha^2\big)\ \ge\ \eta_r^2 .
\end{gather*}
Then $\Adv_{\mathrm{DH}_r}\le\Adv^{\mathsf{MLWE}}_{q',m-n,n,k-r,\alpha_0}+8m\varepsilon+b_r$, where $\eta_r$ may be replaced by any upper bound on it. Condition (ii) can be met if and only if $\alpha\ge2\eta_r\beta$, and at equality only with $\alpha_0=\sqrt2\,\eta_r$.
\end{theorem}
\noindent\emph{Proof idea.} Following Lemur's Thm.~3.1, we resample $S$ over the lattice $\Lambda'_P$ spanned by the kernel basis of \cref{lem:kbasis}, which leaves the hints unchanged, and embed an MLWE instance of rank $k-r$ through $B_P$. Peikert's convolution theorem, with both of its hypotheses, makes the real case statistically close to the original game; condition (ii) is the harmonic one. On $\neg G_r$ the reduction outputs a random bit, which costs $b_r$. The full proof is in \cref{app:pf:thm:dh2mlwe}.

\begin{lemma}[FH from MLWE]\label{lem:fhmlwe}
Fix hashes in $G_r$ (\cref{lem:kbasis}), with any exponents. For one column $s\in\Z^{kd}$ of $S$, let $L$ be the hint map, $\Lambda=\ker_\Z L$, $\Lambda_+=\Lambda\cap\ker_\Z(h_t^\top)$ for the target $h_t$, and $I=h_t^\top\Lambda$, an ideal of $\R$. Let $P$ be the orthogonal projection onto $\ker_{\mathbb R}L$, $H_t$ the matrix of $s\mapsto h_t^\top s$, and $C=\alpha^2H_tPH_t^\top$, the conditional shape of the target. Since $\ker L$ is an $\R$-submodule, $C$ commutes with multiplication by $\R$; its eigenvalues are $\alpha^2\lambda(\xi)$ over the roots $\xi$ of $X^d+1$, where the $h_i$ are the hint hashes and
\[
\lambda(\xi)=\mathrm{dist}\big(\overline{h_t(\xi)},\mathrm{span}\{\overline{h_i(\xi)}\}\big)^2=\frac{\|h_t\wedge\textstyle\bigwedge_ih_i\|^2}{\|\bigwedge_ih_i\|^2}(\xi),
\]
Let $g\in I\setminus\{0\}$; every maximal minor of the matrix of hashes lies in $I$. Let $\eta=\eta_\varepsilon(\Z^{md})$ and $\lambda'=\min_\xi\alpha^2\lambda(\xi)/|g(\xi)|^2$. Assume
\[
\text{(S)}\ \ \alpha\ge\eta_\varepsilon(\Lambda_+),\qquad\text{(F)}\ \ \lambda'\ge4\eta^2 .
\]
Then for every $\sigma$ with $u_-\le\sigma^2\le u_+$, where $u_\pm=\frac12\big(\lambda'\pm\sqrt{\lambda'^2-4\eta^2\lambda'}\big)$,
the reduction below solves search MLWE with the FH solver's success probability up to $O(m\varepsilon)$. For independent capped hashes, therefore,
\[
\Adv^{\mathsf{FH}}\le\Adv^{\mathsf{sMLWE}}_{q',\,m-n,\,n,\,\sigma}+O(m\varepsilon)+b_3,
\]
and likewise for FH$_1$ with $b_2$. Here sMLWE is search MLWE with secret rank $m-n$, $n$ samples, and secret and error from $D_{\Z^d,\sigma}$. A search solver gives a decision distinguisher that checks $x^\top A=b$ and $\|x\|_\infty\le B_x$, so $\Adv^{\mathsf{sMLWE}}\le\Adv^{\mathsf{MLWE}}+\Pr[\|x\|_\infty>B_x]+(2B_x+1)^{md}/q'^{nd}$; at $(n,m)=(6,12)$, $q'=2^{32}-99$ and $B_x=1024$ the last term is below $2^{-15000}$.
\end{lemma}
\noindent The proof is in \cref{app:pf:lem:fhmlwe}.

Both conditions hold for every pair or triple of capped hashes, not only for sampled ones: with $b_h=10$ the largest admissible source width (standard deviation) is about 62.8 for FH$_1$ at $\alpha=1130$ and 44.7 for FH at $\alpha=11\,547$ (at least 62.77 and 44.66), which the full lattice estimator puts at block size at least 756 and 593 (\cref{rem:fhcheck} in \cref{app:proofs}).

\paragraph*{Assumptions used}
Our reductions use a two-vector kernel variant DH$_2$ of Lemur's Dual Hint-MLWE, with both hypotheses of Peikert's convolution theorem, and state the search problem behind the statistical masking step of the EUF-RK argument as FH and FH$_1$. Accordingly, \cref{lem:euf-w}, \cref{thm:slot} and \cref{thm:eqreg} hold under MSIS, DH$_2$ and FH$_1$, while \cref{thm:eqplain} holds under MSIS, MLWE (via \cref{thm:dh2mlwe}) and FH. \Cref{lem:fhmlwe} below then reduces FH and FH$_1$ to search MLWE with large noise, under conditions (S) and (F) that we check for our parameters.

\subsection{Security in the ROM}\label{sec:rom}
\begin{lemma}[An honest non-signer is selected]\label{lem:weight}
If $\Verify$ accepts with $T^*>\Wadv+\WQ^\star$ and $W$ is the true selected stake, then some honest $i^\dagger\in S(b)$ with $w_{i^\dagger}>0$ is unused.
\end{lemma}
\begin{proof}
$W\ge T^*>\Wadv+\WQ^\star$ and $W\le\Wadv+\sum_{i\in S(b)\cap H}w_i$. If every honest entry in $S(b)$ with positive stake were used, this sum would be at most $\WQ^\star$.
\end{proof}

\begin{lemma}[Extraction]\label{lem:extract}
Assume MKS (\cref{ass:mks}) and let $\varepsilon_{\mathsf{ex}}=\varepsilon_{\mathsf{pcs}}+\varepsilon_{\mathsf{sop}}+\varepsilon_{\mathsf{mx}}+\Adv^{\mathsf{bind}}_{\PCS}+q_{\mathsf{fs}}(2+2\ell')/q^{8}$. Except with probability $\varepsilon_{\mathsf{ex}}$ per execution, an accepting aggregate on $(t^*,\mu^*)$ yields $c^*=\sum_{i\in S(b)}r_ic_i$ and $W=\sum_{i\in S(b)}w_i$ for the committed registry, together with an opening $\mathsf{op}^*$ of $c^*$ at $t^*$ to $\mathsf{opk}^*$ such that $\KOTS.\sVrfy(\mathsf{opk}^*,\mu^*,z^*)=1$.
\end{lemma}
\noindent The proof is in \cref{app:pf:lem:extract}. In a fork, the two main executions cost $2\varepsilon_{\mathsf{ex}}$; we absorb the factor 2 into $\varepsilon_{\mathsf{ex}}$ below.

\begin{lemma}[EUF-RK over $\mathcal{W}$]\label{lem:euf-w}
Under the hypotheses of Lemur's Lemma~4.1, the KOTS is also EUF-RK$[\mathcal{W}]$, with the same bound.
\end{lemma}
\noindent The proof is in \cref{app:pf:lem:euf-w}.

\begin{theorem}[Slot-fresh, plain public-key model]\label{thm:slot}
For PPT $\mathcal{A}$ making $q_{\mathsf{agg}}$ queries to $\Hagg$-prefixes,
\begin{multline*}
\Adv^{\mathsf{slot},\mathsf{plain}}\le\varepsilon_{\mathsf{ex}}+n_h\frac{q_{\mathsf{agg}}}{|\mathcal{W}|}\\
+n_h\sqrt{q_{\mathsf{agg}}\big(\varepsilon_{\mathsf{ex}}+\Adv^{\mathsf{pos}}_{\HVC}+2^\tau\Adv^{\mathsf{EUF\text{-}RK}}_{\KOTS}\big)}.
\end{multline*}
\end{theorem}
\noindent\emph{Proof idea.} By \cref{lem:weight}, an aggregate that passes a threshold above the adversary's and the used honest stake contains an unused honest entry $i^\dagger$. We extract the openings (\cref{lem:extract}) and fork $\Hagg$ at the forgery's prefix query, resampling only $r_{i^\dagger}$. The difference of the two extractions opens $\Delta r\,c_{i^\dagger}$, which either breaks HVC position binding or gives an EUF-RK forgery with multiplier $\Delta r\in\mathcal{W}'$ for a key embedded at a guessed slot. The full proof is in \cref{app:pf:thm:slot}.

\begin{theorem}[Equivocation, registered keys]\label{thm:eqreg}
Assume MKS and that adversarial keys satisfy $\Pi_{\mathsf{reg}}$ with parameters $(\beta_{\mathsf{tl}},\varepsilon_{\mathsf{tl}})$ (\cref{def:reg}). If $\wVrfy$ accepts norm $\beta_\sigma+\beta_{\mathsf{tl}}$, then
\[
\Adv^{\mathsf{eq},\mathsf{reg}}\le\varepsilon_{\mathsf{ex}}+\Adv^{\mathsf{pos}}_{\HVC}+q_{\mathsf{agg}}N\varepsilon_{\mathsf{tl}}+n_h2^\tau\,\Adv^{\mathsf{EUF\text{-}RK}[\mathcal{W}]}_{\KOTS}.
\]
\end{theorem}
\noindent\emph{Proof idea.} If the aggregate does not verify against the honest aggregate opening key, a reduction that knows every honest secret extracts and breaks position binding; it may rewind freely because it needs no challenge. Otherwise it embeds an EUF-RK$[\mathcal{W}]$ challenge at a guessed honest entry and slot and subtracts the other signers' $r_iz_i$, which gives a forgery \emph{without} rewinding. The full proof is in \cref{app:pf:thm:eqreg}.

\begin{theorem}[Equivocation, plain public-key model]\label{thm:eqplain}
Use the capped pivot hash with $k=6$ and widths that satisfy \cref{thm:dh2mlwe} for $r=2$ and $r=3$ (the plain-model set). Let $Q\le2(q_{\mathsf{msg}}+q_{\mathsf{agg}}+1)$ bound the distinct message-hash values in the two runs of a fork, including those the simulator draws itself. Under MKS, MLWE (through \cref{thm:dh2mlwe}), MSIS with bound $2\beta_\sigma+2\alpha_w\beta_z$, and FH and FH$_1$ (\cref{ass:fh}),
\begin{multline*}
\Adv^{\mathsf{eq},\mathsf{plain}}\le\varepsilon_{\mathsf{ex}}+n_h\frac{q_{\mathsf{agg}}}{|\mathcal{W}|}+n_h\Big(q_{\mathsf{agg}}\big(\varepsilon_{\mathsf{ex}}+\Adv^{\mathsf{pos}}_{\HVC}+\varepsilon_{\mathsf{col}}\\
+2^\tau Q^3\big(\Adv_{\mathrm{DH}_2}+\Adv_{\mathrm{DH}_3}+2\Adv^{\mathsf{MSIS}}+2\varepsilon_z\\
+\Adv^{\mathsf{FH}_1}+\Adv^{\mathsf{FH}}\big)\big)\Big)^{1/2},
\end{multline*}
where $\varepsilon_{\mathsf{col}}\le Q^2/(2D_h)$ bounds a collision between two fresh hash values, and $\varepsilon_z\le2md\,e^{-\pi\beta_z^2/(45\alpha^2)}$ bounds $\|S^\top h^*\|_\infty>\beta_z$ for the fresh target hash (below $2^{-149}$ at $\beta_z=6\sqrt{45}\,\alpha$). There is no condition on the exponents.
\end{theorem}
\noindent\emph{Proof idea.} As in \cref{thm:slot} we fork $\Hagg$, now with up to two signed hashes at the target slot. Depending on how many hashes the target signed, a DH$_2$ or DH$_3$ hop replaces its key $SA$ by $(S+U)A$ with $U$ uniform in the joint kernel of the hashes. A fork then gives $x=\Delta z-\Delta r\,S^\top h^*$ with $x^\top A=0$: either $x\ne0$, an MSIS solution, or the forger has produced $\Delta r\,h^{*\top}S$, an FH or FH$_1$ break. The full proof is in \cref{app:pf:thm:eqplain}.

\subsection{The quantum random oracle model}\label{sec:qrom}
\Cref{thm:slot,thm:eqplain} fork $\Hagg$, and no quantum analogue of the forking lemma for multi-signatures is known. \Cref{thm:eqreg} has no fork, and after the split above its only rewinding happens inside reductions that know every secret. This isolates what remains open in a single assumption about the proof systems.

\begin{assumption}[QROM soundness of the proofs, QKS]\label{ass:qks}
In the QROM, against adversaries making $q_H$ quantum queries, the merged proof of \cref{alg:scheme} is knowledge sound for the relation of \cref{ass:mks}, with error $\varepsilon^{\mathsf Q}_{\mathsf{pcs}}+\varepsilon^{\mathsf Q}_{\mathsf{sop}}$ for its Greyhound and Lemur+ parts, relative to the committed table (binding of $\PCS$ included). The extractor may rewind.
\end{assumption}

\begin{lemma}[The claim and sumcheck in the QROM]\label{lem:scqrom}
For the protocol of \cref{sec:construction} with challenges from sets of size at least $q^8$, $\varepsilon^{\mathsf Q}_{\mathsf{sc}}=O\big(q_H^2(2\ell'+2)/q^{8}\big)$. This is an asymptotic statement: at $q_H=2^{64}$, $N=2^{20}$ ($\ell'=25$) the expression is $2^{-122.3}$, so a concrete bound of $2^{-120}$ would need the hidden constant to be at most about 4.9, which we have not established.
\end{lemma}
\noindent The proof is in \cref{app:pf:lem:scqrom}.

\begin{theorem}[Equivocation with registered keys, QROM; conditional]\label{thm:eqregq}
Under \cref{ass:qks}, registration with $\Pi_{\mathsf{reg}}$, and MSIS, \cref{ass:dh2} (one hint) and FH$_1$ against QPT algorithms, and assuming that the two-input measure-and-reprogram step of the proof sketch applies to the signing interface, for QPT adversaries making at most $q_H$ quantum queries in total to $H$, $\Hagg$ and the Fiat--Shamir oracles,
\begin{multline*}
\Adv^{\mathsf{eq},\mathsf{reg}}_{\mathsf{QROM}}\le\varepsilon^{\mathsf Q}_{\mathsf{sc}}+\varepsilon^{\mathsf Q}_{\mathsf{pcs}}+\varepsilon^{\mathsf Q}_{\mathsf{sop}}+\Adv^{\mathsf{pos}}_{\HVC}\\
+O(q_H^2)\,\varepsilon_{\mathsf{tl}}+n_h2^\tau(2q_H+1)^{4}\big(\Adv^{\mathsf{DH}}+\Adv^{\mathsf{MSIS}}\\
+\Adv^{\mathsf{FH}_1}+O(q_H^3/D_h)\big).
\end{multline*}
\end{theorem}
\noindent A proof sketch is in \cref{app:pf:thm:eqregq}. It leaves one step open: the measure-and-reprogram theorem of~\cite{don2020measure} bounds a success probability for an oracle algorithm, and we have not written the algorithm that includes the classical signing interface, handles both measurement orders and supplies the signed hint at the moment the signing query is answered. We therefore state the result conditionally.

\begin{corollary}[All forgery types with registered keys, QROM]\label{cor:regqrom}
In the registered-key game, the bound of \cref{thm:eqregq} also covers slot-fresh forgeries: $\WQ^{\mathsf{slot}}\ge\WQ^{\mathsf{eq}}$, so every slot-fresh win is an equivocation win, and the target signing nothing at $t^*$ is the case of zero signing queries. Replacing the disclosure of secrets at registration by a proof of knowledge that is online-extractable in the QROM, e.g.\ through Unruh's transform~\cite{unruh2015} or a commit-and-open proof~\cite{don2022commitopen}, is a separate step whose extraction loss and simulation have to be added.
\end{corollary}
For deployments that register validator keys, which PoS chains do, this replaces \cref{thm:slot,thm:eqplain} in the QROM. A quantum forking lemma is then needed only for the plain public-key model.

With \cref{lem:scqrom}, what is open is \cref{ass:qks}, which concerns only Greyhound and LaBRADOR. Recent QROM results for succinct reductions~\cite{chiesa2026postquantum} cover hash-based (BCS) commitments; for the Ajtai commitments inside Greyhound and LaBRADOR it would need collapse-binding together with quantum rewinding~\cite{liu2019revisiting}. The loss $(2q_H+1)^4$ makes \cref{thm:eqregq} asymptotic only.

\subsection{Parameters and concrete security}\label{sec:params}
\paragraph*{Concrete cost of the pivot hash}
We ported Lemur's parameter script (\texttt{lemur-sig/lemur}, \texttt{parameter/lemur\_param.sage}) to Python. The port keeps its search logic and its MSIS estimator, and replaces the lattice-estimator call by the same ADPS16 primal-uSVP ``rough'' estimate. It reproduces the sizes of Lemur's Table~4 exactly at $\tau=20$, with the same $(n,m,q')$ and root Hermite factors. We also run Lemur+'s own Sage script, adapted to $k=6$ and the pivot hash. That script fixes the KOTS modulus to the proof modulus $q'=q=2^{32}-99$, so that $\pi_{\mathsf{sig}}$ can check the KOTS relation natively, and it requires $q>2\beta_{\mathsf{KOTS}}$ with $\beta_{\mathsf{KOTS}}=2\beta_\sigma+2\alpha_w\beta_z$.

With $d=256$ and $\lambda=128$, the condition $|\mathcal{T}_{\alpha_H}|^{k-3}\ge2^{2\lambda}$ gives $\alpha_H=14$ for $k=6$, compared with 60 for $k=4$; after the cap, $A_c\approx2^{262.7}$ tails remain. For the widths we use \cref{thm:dh2mlwe} with the bounds of \cref{lem:kbasis} at $b_h=10$ and $\varepsilon=2^{-128}$. There are two parameter sets, because only \cref{thm:eqplain} needs three hashes:
\begin{itemize}[leftmargin=*]
\item \emph{Registered keys and slot-fresh} (\cref{thm:slot,thm:eqreg,thm:eqregq}, which use EUF-RK and hence only DH$_2$ and FH$_1$): $\beta=102$, $\eta_2=5.54$, $\alpha=\lceil2\eta_2\beta\rceil=1130$, $\alpha_0=7.83$, $\beta_z=45\,482$.
\item \emph{Plain-model equivocation} (\cref{thm:eqplain}, DH$_3$ and FH): $\beta=\beta_{\mathrm{E3}}\le1044.04$, $\eta_3=5.53$, $\alpha=11\,547$, $\alpha_0=7.82$, $\beta_z=464\,758$.
\end{itemize}
Both sets satisfy (i) and (ii) of \cref{thm:dh2mlwe} with the unrounded constants, with $\eta_r$ replaced by the upper bound $\sqrt{\ln(2n_r(1+2^{128}))/\pi}$, $n_r=(k-r)d$. We evaluate MLWE with standard deviation $\alpha_0/\sqrt{2\pi}=3.12$ (Gaussian parameter $\alpha_0$); Lemur's script passes its $\alpha_0$ unchanged. The modulus condition limits the width. For $k=6$ and $\tau=20$ it allows $\alpha\le27\,389$, $4937$ and $875$ for $N=2^{10},2^{15},2^{20}$. The registered-key set therefore fits Lemur+'s proof for $N\le2^{15}$, and the plain-model set only for $N=2^{10}$.{} \Cref{tab:pivot} gives the KOTS parameters.

\begin{table}[t]
\centering
\caption{KOTS parameters at $\delta\le1.00374$ ($\lambda=128$, $d=256$, $\tau=20$): Lemur's hash and widths ($k=4$, $\alpha=83$, our port), and the capped pivot hash ($k=6$) with the registered-key widths (Lemur+'s script, $q'=2^{32}-99$) and the plain-model widths (our port, free $q'$). $z^*$ in KiB. ``Fits'' means $\alpha$ is below the limit for $q'=2^{32}-99$. $^\dagger$The script's choice (6,12) passes the ADPS16 test but the full lattice estimator gives block size 433 $<439$; (6,13) gives 532. $^\ddagger$Likewise (6,13) gives 432; (6,14) gives 518.}
\label{tab:pivot}
\scriptsize
\setlength{\tabcolsep}{3pt}
\begin{tabular}{@{}lllcccc@{}}
\toprule
$N$ & set & $\alpha$ & $(n,m)$ & $\log q'$ & $z^*$ & fits\\
\midrule
$2^{10}$ & $k=4$ (Lemur) & 83 & (5,11) & 29 & 8.2 & --\\
 & registered & 1130 & (6,12) & 32 & 10.1 & yes\\
 & plain & 11\,547 & (6,13) & 36 & 12.2 & yes\\
$2^{15}$ & $k=4$ (Lemur) & 83 & (5,12) & 35 & 10.1 & --\\
 & registered & 1130 & (7,13) & 32 & 11.8 & yes\\
 & plain & 11\,547 & (6,14)$^\ddagger$ & 42 & 14.4 & no\\
$2^{20}$ & $k=4$ (Lemur) & 83 & (6,13)$^\dagger$ & 34 & 11.8 & --\\
 & registered & 1130 & -- & -- & -- & no\\
 & plain & 11\,547 & (7,14) & 41 & 15.3 & no\\
\bottomrule
\end{tabular}
\end{table}

\paragraph*{Effect on $\Scheme$}
$\Scheme$ replaces Lemur's aggregated HVC opening by $\pi_{\mathsf{sig}}$ and the registry proof, so only $z^*$ and $\pi_{\mathsf{sig}}$ matter for us. With the registered-key widths, $z^*$ is 10.1 and 11.8\,KiB for $N=2^{10},2^{15}$, as with Lemur+'s own parameters, and $\pi_{\mathsf{sig}}$, measured with Lemur+'s proof-shape benchmark rebuilt for $k=6$ at our target, is 54.6 and 54.7\,KiB (Lemur+ with $k=4$: 51.7 and 54.5\,KiB). Key generation becomes 1.5 times slower. At $N=2^{20}$ no width that satisfies \cref{thm:dh2mlwe} fits the 32-bit modulus; this needs either a kernel basis of norm at most 79 for two hashes with equal exponents, or a proof system with a larger modulus.
Without the pivot hash, the same proof applies whenever $\Delta$ is a unit mod $q'$, but the entries of $\mathrm{adj}$ grow to $\ell_1\approx2\alpha_H^2$, with $\alpha_H=14$--60.

\paragraph*{Concrete security}
The reductions are not tight; \cref{tab:loss} lists, for each statement, the advantage the underlying problem must reach for 128-bit security, with $q_H=2^{64}$, $n_h\le2^{15}$ and $\tau=20$.

\begin{table}[t]
\centering
\caption{Advantage that the problem at each interface must reach so that the stated bound is at most $2^{-128}$ (every query budget $\le q_H=2^{64}$, $Q\le q_H$ as a global budget over both runs of a fork, $n_h\le2^{15}$, $\tau=20$). The last column composes with Lemur's EUF-RK reduction for a single challenge key ($N_K=1$, loss $(Q+1)^2$). With per-run budgets, $Q\le2(q_{\mathsf{msg}}+q_{\mathsf{agg}}+1)$ adds up to 6 bits in the last row. In this convention, Fiat--Shamir terms such as LaBRADOR's $q_H\cdot2^{-128}$ also have to be strengthened; in the usual time-over-advantage sense they already give 128-bit security.}
\label{tab:loss}
\scriptsize
\setlength{\tabcolsep}{3pt}
\begin{tabular}{@{}llll@{}}
\toprule
Statement & Loss & Interface & Composed\\
\midrule
Lemur EUF-RK, $N_K$ keys & $N_K(Q+1)^2$ & -- & $2^{-256}$ ($N_K=1$)\\
\Cref{thm:slot} (slot, plain) & $n_h\sqrt{q_H2^\tau\cdot}$ & $2^{-370}$ & $2^{-498}$\\
\Cref{thm:eqreg} (eq, registered) & $n_h2^\tau$ & $2^{-163}$ & $2^{-291}$\\
\Cref{thm:eqplain} (eq, plain) & $n_h\sqrt{q_H2^\tau Q^3\cdot}$ & $2^{-562}$ & --\\
\bottomrule
\end{tabular}
\end{table}

\Cref{thm:eqreg} has the smallest loss: its bound needs advantage $2^{-163}$ at the EUF-RK interface. Its reduction embeds a single challenge key, so Lemur's EUF-RK is used with $N_K=1$, and the underlying problems would need about $2^{-163-128}=2^{-291}$. (Lemur's own Lemma~4.1 is stated for $N_K$ keys; with $N_K=2^{20}$ the figure would be $2^{-311}$.) A provable instantiation is therefore far from practical.

Some additive terms are also large at these budgets. With $\varepsilon=2^{-128}$, the statistical term $8m\varepsilon$ of \cref{thm:dh2mlwe} is $2^{-121.4}$ at $m=12$, and keeping it below $2^{-562}$ inside \cref{thm:eqplain} would need $\varepsilon\le2^{-562}/(8m)$, which raises the smoothing parameter and the widths. The term $n_hq_{\mathsf{agg}}/|\mathcal{W}|$ of \cref{thm:slot,thm:eqplain} is $2^{-52}$ at $\alpha_w=23$ and would need $\log_2|\mathcal{W}|\ge207$. Under the square root of the fork, the claim and sumcheck part of $\varepsilon_{\mathsf{ex}}$ at $N=2^{15}$, $n_hq_{\mathsf{agg}}\cdot42\cdot2^{64}/q^8\approx2^{-46.3}$, would need challenge sets of size $q^{14}$, and the collision term is about $2^{-25}$ after the square root. The bad-event term of \cref{lem:kbasis} is multiplied by the guessing factor: $2^\tau Q^3b_3\approx2^{20}$ at $Q=2^{64}$, so with the empirical cap rate the plain-model bound is vacuous for $Q\gtrsim2^{57}$. This term is statistical and does not shrink with larger lattice parameters; a sharper count of the dependent triples among the adversary's queries, or a hash with a larger tail space, would be needed. These numbers describe what the printed bounds certify at a fixed query budget; they do not correspond to attacks. A fixed-budget advantage bound, a time-to-advantage ratio and a core-SVP estimate answer different questions.

Like Lemur and most forking-based schemes, we therefore set parameters heuristically. Lemur targets a root Hermite factor $\le1.0045$. By the BKZ formula of its MSIS estimator, $\delta(335)\approx1.0045$, i.e.\ block size 335 and only about 98 bits in the classical core-SVP model ($0.292\beta$). We therefore take \textbf{128-bit core-SVP} as our main target: block size at least 439 ($0.292\cdot439=128.2$), $\delta\le1.00374$, for both the MSIS and the MLWE instances. With the registered-key widths, Lemur+'s script (which checks MLWE with the full lattice estimator) reaches $\delta_{\mathrm{LWE}}=1.00334$, $\delta_{\mathrm{SIS}}=1.00338$ for the KOTS and at most $1.00331$ for the HVC (\cref{tab:pivot}). The 32-bit modulus forces these strong values, so the same parameters also meet the quantum target below.
\paragraph*{Check with the full lattice estimator}
Lemur's script tests MLWE with the ADPS16 primal-uSVP estimate only (\texttt{LWE.estimate.rough}); our port reproduces it exactly. We reran the plain-model KOTS instances through the full lattice estimator~\cite{albrecht2015concrete} (\texttt{LWE.estimate}: uSVP, BDD, dual and their hybrids; secret and error $D_{\Z,3.12}$, i.e.\ Gaussian parameter $\alpha_0=7.82$) and took the smallest block size over all attacks: 530, 518 and 440 for $N=2^{10},2^{15},2^{20}$ (at $2^{15}$ the script's $(6,13)$ reaches only 432, so we use $(6,14)$), all at least the 439 needed.
In $\Scheme$ only $z^*$ comes from \cref{tab:pivot}; $\pi_{\mathsf{sig}}$ and $\pi_{\mathsf{ev}}$ are LaBRADOR/Greyhound proofs whose size is almost flat in the witness, so their growth comes from their own retuning (\cref{sec:bench}, \appref{tab:rhf}).
\paragraph*{Quantum core-SVP}
Our target is 128-bit \emph{classical} core-SVP ($0.292\beta$). In the quantum core-SVP model ($0.265\beta$~\cite{alkim2016newhope}), block size 439 gives only 116 bits; 128 quantum bits need block size at least 484 ($0.265\cdot483<128$), i.e.\ $\delta\le1.00349$. Lemur+'s script at that target selects the same KOTS parameters ($z^*$ of 10.1 and 11.8\,KiB), with $\pi_{\mathsf{sig}}$ of 55.1 and 58.2\,KiB, and the ring-valued $\pi_{\mathsf{ev}}$ is 57.0\,KiB at $2^{21}$ and 62.5\,KiB at $2^{26}$. With the merged proof (\cref{tab:merge}) the aggregate is then about 88 and 99\,KiB (\cref{tab:est}).

\paragraph*{Attacks outside the model}
We also considered attacks that the games of \cref{def:euf} do not capture.
\emph{Registry authenticity.} A verifier that accepts a wrong $\CReg$ accepts certificates for a registry of the attacker's choice. $\CReg$ must be part of finalized consensus state, and a light client must obtain each new epoch's $\CReg$ through a certificate under the previous one; long-range attacks with keys of exited validators are then the usual weak-subjectivity problem of PoS.
\emph{Framing of zero-stake entries.} Unforgeability implies that no honest unused entry with positive stake appears in $b$ (otherwise $T^*=W$ wins), so $b$ is accountable for positive stake. An entry with $w_v=0$ can be listed without having signed; registries should reject zero stakes, or accountability should ignore them.
\emph{Double signing and state rollback.} Each one-time key may sign once. An honest validator that signs two messages at one slot, for instance after restoring a snapshot, publishes two hints; forging a third message then requires FH (\cref{ass:fh}), unless the three hashes are dependent, which for two fixed hashes has probability about $2^{-182}$ per attempt. Signers should persist the slot counter before releasing a signature, and the chain can slash two signatures at one slot.
\emph{Cross-context replay.} $\mu$ must bind the chain identifier, the epoch and the slot; $\CReg$ and $t$ are already in every hash prefix.
\emph{Verifier denial of service.} Checking an aggregate costs about 0.3--1.1\,s, so a flood of invalid aggregates is expensive. The verifier should check $W\ge T$, the sizes, $\|z^*\|_\infty$ and the eight values $\mathrm{ct}(S_u)$ before the sumcheck and the merged proof, and rate-limit peers.
\emph{Aggregator censorship.} An aggregator can omit signatures, which harms liveness but not safety; several aggregators per slot, or forwarding individual signatures, mitigate this.
\emph{Implementation of the proof system.} The constant-term defect of \appref{rem:labbug}, and an independent analysis that reports completeness counterexamples and inaccurate extraction bounds for LaBRADOR's parameter selection~\cite{wang2026leash}, show that the security of $\Scheme$ rests on the correctness of the proof-system code and of its parameters, which MKS (\cref{ass:mks}) assumes.
\emph{Side channels.} Key generation samples discrete Gaussians and must be constant-time; signing is a fixed linear map, and the cap loop of the pivot hash depends only on the public message.

\begin{remark}[Scope of the results]\label{rem:status}
\emph{What is proved.} EUF-RK over $\mathcal{W}$ is \cref{lem:euf-w}; with the capped pivot hash it holds under MSIS, DH$_2$ (reduced to MLWE in \cref{thm:dh2mlwe}) and FH$_1$ (reduced to search MLWE in \cref{lem:fhmlwe}). Slot-fresh security in the plain model and equivocation security under registered keys use only EUF-RK, at the registered-key widths ($\alpha=1130$), which fit Lemur+'s 32-bit proof modulus for $N\le2^{15}$; all measured sizes use these widths (\cref{tab:pivot,tab:est}). Plain-model equivocation (\cref{thm:eqplain}) needs DH$_3$ and FH, hence $\alpha=11\,547$, which fits that modulus only at $N=2^{10}$; we have not measured a complete instantiation at these widths. On the good event $G_r$ of \cref{lem:kbasis}, every condition of \cref{thm:dh2mlwe,lem:fhmlwe} holds for all capped hashes, including Peikert's harmonic condition and the per-root condition (F); the complement costs $b_r$. The FH$_1$ instances have block size at least 756 (221-bit core-SVP) at the registered-key widths. In the QROM, \cref{thm:eqregq} lifts \cref{thm:eqreg} conditionally; \cref{thm:slot,thm:eqplain} would need a quantum forking lemma for multi-signatures, which is not known.

\emph{What is assumed.} The ROM results assume that the merged proof is knowledge sound with transcript-preserving extraction (MKS, \cref{ass:mks}); the registered-key results assume a registration predicate with the signature tail property (\cref{def:reg}), for which we have no efficient instance; and the security proofs model $\Hagg$ as an ideal vector-valued oracle, whereas the implementation expands all $r_v$ of one prefix from a single 256-bit seed with AES-256-CTR, which is a heuristic instantiation (the fork resamples one coordinate). The QROM result additionally assumes \cref{ass:qks} and the measure-and-reprogram step discussed after \cref{thm:eqregq}.

\emph{What is open.} The factors $n_h2^\tau$, and $Q^3$ in \cref{thm:eqplain}, come from guessing, and the additive terms above are large at $q_H=2^{64}$; a concrete-security instantiation would need a common error budget, a larger $\alpha_w$ and larger challenge sets, and a guessing-free reduction is open. The cap probability $p_c$ is estimated, not proved. At $N=2^{20}$ the proven widths exceed the 32-bit modulus.
\end{remark}

\section{Benchmarks}\label{sec:bench}
We ran the authors' C code for LaBRADOR and Greyhound (\texttt{lattice-dogs/labrador}, commit \texttt{8b6626b}; $q=2^{32}-99$, ring degree 64, AVX-512) on one core of a 2-core, 8\,GB VM (about 7\,GB usable), which also ran other jobs, so timings vary by about $\pm20\%$ between runs. The code and raw output are in \texttt{bench/}. Sizes printed by the LaBRADOR code are in KB ($10^3$\,B); our own aggregates are in KiB ($2^{10}$\,B).

\paragraph*{Security target of the proofs}
The code fixes the MSIS hardness of its commitments to $\delta=1.00444$, about Lemur's level rather than 128-bit core-SVP. We made $\delta$ a compile-time parameter and use $\delta=1.00374$ throughout; \appref{app:sis} checks the code's closed-form rule against an MSIS estimator. Moving from $1.00444$ to $1.00374$ adds 3--10\,KB per proof, and times grow by up to about $2\times$ for small instances; $1.00315$ adds another 4.5--8.7\,KB (\appref{tab:rhf}).

\paragraph*{Lemur+'s proof}
Lemur+'s artifact vendors the same LaBRADOR backend, so its reported 44--52\,KB proofs are also at $\delta=1.00444$. Regenerated with its own script at $\delta\le1.00374$, $\tau=20$, Lemur+ is about 60, 65 and 67\,KiB for $N=2^{10},2^{15},2^{20}$, against the 51--55\,KiB reported at 1.0045 (\appref{app:lemurplus}).

At the code's default target, Greyhound proofs stay between 46 and 55\,KB up to $2^{26}$ coefficients in a balanced layout, whose verification grows roughly as the square root of the table size; placing the validators along one dimension instead makes verification linear in $N$ and fails at $2^{15}$ (\appref{tab:bench}). The sumcheck reduction is what makes the balanced layout applicable to our claim. With a predicted witness norm, Greyhound's parameter search succeeds up to $2^{29}$ coefficients, and we extrapolate about 67\,KB and 4.5\,s of verification at $2^{31}$ ($N=2^{20}$; \appref{tab:scale}).

\paragraph*{End-to-end registry front end}
We implemented the whole registry path in C (\texttt{bench/ring/lawmts\_ring.c}). The registry table holds $\omega$ key ring elements and the stake of each validator and is committed with Greyhound; $\omega$ is a compile-time parameter (\texttt{NK}). The runs below use $\omega=5$; with $\omega=6$, as Lemur+'s HVC needs at $N=2^{10}$ and $2^{20}$, we reran $N=2^{10}$: the proof $\pi_{\mathsf{sc}}$ is unchanged, the verifier's $D_k$ take 0.048 instead of 0.038\,s, and the relation and the negative tests (wrong $W$, wrong $y$) behave as before. These runs draw stakes uniformly below $2^{20}$, outside the registry domain ($w_{\max}=2047$): they measure sizes and times, which do not depend on the stake values, but they do not exercise the range check, which the stake sweep of \appref{app:stake} does. The aggregator computes $c^*$ and $W$, expanding all $r_v$ of a prefix from one 256-bit random-oracle seed with AES-256-CTR (nonce $v$), as in the AES variant of Dilithium; the proofs instead treat $\Hagg$ as an ideal vector-valued oracle, so this expansion is a heuristic instantiation; it then computes the eight values $S_u$ from the aggregated key chunks $M_{j,h,k}$, combines them with $\lambda$, runs one Fiat--Shamir sumcheck over $\mathcal{S}$ with challenges in $\mathcal{V}$, and opens $\tilde K$ at the resulting ring-valued point with Greyhound. The verifier computes $\tilde A(\zeta)$ with the ring version of \cref{lem:fastx}.
For comparison we also implemented a scalar variant (five $\Z_q$ sumchecks and a five-point Greyhound opening); it is not sound under Fiat--Shamir (\cref{rem:fsfield}), and we use it only as a timing baseline.

\Cref{tab:e2e} gives the measurements, and the negative tests behave as they should. An honest aggregate is accepted: the prover's $\mathrm{ct}(S_u)$ matches $\langle\rho^{(u)},c^*\rangle+\gamma^{(u)}W$, the multilinear extension of the committed table, evaluated directly, equals the sumcheck's final value, and the opening passes both \texttt{principle\_verify} and the composite verifier at $2^{21}$ and $2^{26}$. A wrong $W$ fails all eight constant-term checks, and a wrong non-constant coefficient in one $S_u$ is caught by the final sumcheck check. A wrong $\tilde K(\zeta)$ fails both the sumcheck and the opening, also through the composite verifier. Finally, a prover that runs the sumcheck on a registry other than the committed one passes the sumcheck but fails the opening; this is the binding that \cref{lem:extract} relies on. The composite prover completed in every ring run; \appref{app:compl} discusses completeness and retries.

\begin{table}[t]
\centering
\caption{Measured ring-valued front end at $\delta\le1.00374$ (and $1.00349$ for $\pi_{\mathsf{ev}}$), one core of a 2-core, 8\,GB VM (about 7\,GB usable). $r_v$ expansion is included in the verifier time. $\CReg$ is Greyhound's outer commitment of $\kappa_1$ elements of $\mathcal{S}$ (256\,B each). At $2^{20}$ the prover does not fit in memory; the verifier's work does not depend on the table and is measured on a random transcript.}
\label{tab:e2e}
\scriptsize
\setlength{\tabcolsep}{2.5pt}
\begin{tabular}{@{}lccc@{}}
\toprule
$N$ (table) & $2^{10}$ ($2^{21}$) & $2^{15}$ ($2^{26}$) & $2^{20}$ ($2^{31}$)\\
\midrule
Epoch commitment & 0.2\,s & 7.4\,s & --\\
$\CReg$ size ($\kappa_1$) & 1.75\,KiB (7) & 2.0\,KiB (8) & --\\
Prover: agg.; $S_u$; $A$; sumcheck (s) & .03; .16; .04; .23 & 1.3; .4; 1.5; 8.4 & --\\
Prover: $\pi_{\mathsf{ev}}$ & 0.39\,s & 4.1\,s & --\\
$\pi_{\mathsf{sc}}$ (measured) & 9{,}984\,B & 12{,}544\,B & 15{,}104\,B\\
$\pi_{\mathsf{ev}}$ ($1.00374$ / $1.00349$) & 53.9 / 57.0\,KB & 58.2 / 62.5\,KB & --\\
Verifier: front end & 0.04\,s & 0.08\,s & 0.74\,s\\
Verifier: $\pi_{\mathsf{ev}}$ ($1.00374$) & 0.11\,s & 0.70--0.84\,s & --\\
\bottomrule
\end{tabular}
\end{table}

Compared with the scalar version, the verifier's front end costs a fixed 0.04\,s more (the $D_k$ of \cref{lem:fastx} are ring elements), but at $2^{20}$ it is faster (0.74 versus 1.2\,s), because one combined copy replaces five. The prover's sumcheck is about twice as slow (8.4 versus 3.9\,s at $2^{26}$), since rounds multiply in $\mathcal{S}$; it parallelizes trivially. The one-point ring opening is slightly smaller than the five-point scalar one (53.9 versus 54.0\,KB, 58.2 versus 58.7\,KB).

\paragraph*{One recursion for $\pi_{\mathsf{ev}}$ and $\pi_{\mathsf{sig}}$}
Both proofs end in a LaBRADOR principal statement, so they can be merged: we concatenate the witnesses, shift the indices of the second statement's constraints, and hash both statement digests into the digest of the merged statement. Simply adding the two norm bounds is not sound (\cref{rem:mergenorm}). We therefore check each part's norm separately, with one Johnson--Lindenstrauss projection per part, and prove the merged statement with \emph{one} composite. The Lemur+ statement is its own proof-shape benchmark, with $k=6$ and the registered-key parameters of \cref{tab:pivot}; the Greyhound statement is the one-point ring-valued one (\texttt{bench/ring/merge\_ring.c}, LaBRADOR patch in \texttt{bench/ring/jlsplit/}).

\begin{table}[t]
\centering
\caption{Separate versus merged recursion for $\pi_{\mathsf{ev}}$ (one ring point) and $\pi_{\mathsf{sig}}$ (registered-key parameters, $\delta\le1.00374$; the quantum target $\delta\le1.00349$ is in parentheses), in KiB, including Greyhound's own messages. The merged proof checks each part's norm separately (\cref{rem:mergenorm}).}
\label{tab:merge}
\scriptsize
\setlength{\tabcolsep}{3pt}
\begin{tabular}{@{}lcc@{}}
\toprule
$N$ (table) & $2^{10}$ ($2^{21}$) & $2^{15}$ ($2^{26}$)\\
\midrule
Separate: $\pi_{\mathsf{ev}}+\pi_{\mathsf{sig}}$ & 108.4 (111.3) & 112.9 (120.7)\\
Merged, per-part norms & 58.7 (62.0) & 63.3 (64.6)\\
Saving & 49.7, 46\% & 49.6, 44\%\\
Verify, separate / merged (s) & 0.25 / 0.26 & 0.98 / 1.05\\
Merged runs complete, first attempt & 5/5 (1/1) & 2/2 (1/1)\\
Verifier rejects with either bound $/64$ & 7/7 & 3/3\\
\bottomrule
\end{tabular}
\end{table}

Every merged run completed at the first attempt (\cref{tab:merge}); with the scalar five-point statement, only 3 of 8 runs succeeded. A merged statement with a perturbed $y$ is rejected by the relation check, \emph{and} by the composite verifier in all 10 salted attempts; with the scalar statement, the composite verifier had accepted such a statement (\appref{rem:labbug}). Lowering either part's bound by a factor 64 on the verifier's side makes it reject every merged proof, so both checks are active. This is a functional test; it does not test the extraction threshold for an oversized witness, which is what MKS (\cref{ass:mks}) assumes.

\begin{remark}[Merging needs separate norm bounds]\label{rem:mergenorm}
A LaBRADOR principal statement has a single bound on the total norm of its witness. If two statements are merged by adding their bounds, the knowledge extractor gives a Greyhound part $u$ and a Lemur+ part $v$ with $\|u\|^2+\|v\|^2\le\beta_{\mathsf{ev}}^2+\beta_{\mathsf{sig}}^2$, not $\|u\|\le\beta_{\mathsf{ev}}$. In our statements $\beta_{\mathsf{ev}}^2\approx8\cdot10^8$ and $\beta_{\mathsf{sig}}^2\approx5.9\cdot10^{12}$, so $u$ may be about 80 times longer than Greyhound's own bound. Hashing both statements binds their descriptions, but it does not enforce the dropped inequality. The binding of the registry commitment would then have to hold at the merged bound, and with $q\approx2^{32}$ it cannot: Greyhound's parameter selection finds no inner rank $\kappa\le32$ at that norm (\texttt{bench/ring/greyhound\_ml.c}, \texttt{GH\_EXTRA\_NORMSQ}).

The norm bound of a LaBRADOR statement is enforced only in its first level, through the Johnson--Lindenstrauss projection $p=\Pi s$ that the prover sends and the verifier checks against $\beta$. Later levels bound the norm of the next witness, and that norm matters only for the binding of the first-level commitments, whose ranks LaBRADOR already chooses for the merged witness. We therefore changed the first level of LaBRADOR's principal prover and verifier (\texttt{chihuahua.c}). The prover sends two projections, $p_{\mathsf{ev}}=\Pi_{\mathsf{ev}}u$ and $p_{\mathsf{sig}}=\Pi_{\mathsf{sig}}v$, with matrices derived from the transcript under separate domain tags. The verifier checks $\|p_{\mathsf{ev}}\|^2\le256\beta_{\mathsf{ev}}^2$ and $\|p_{\mathsf{sig}}\|^2\le256\beta_{\mathsf{sig}}^2$, and the two projection relations are collapsed with independent challenges into the lifted $\Z_q$ constraint. For a fixed witness, the Johnson--Lindenstrauss lemma applied to each part suggests extracted parts with $\|u\|\lesssim2\beta_{\mathsf{ev}}$ and $\|v\|\lesssim2\beta_{\mathsf{sig}}$, as in two separate proofs. Turning this into explicit slack factors $c_{\mathsf{ev}},c_{\mathsf{sig}}$ and a joint knowledge error for the modified recursion, with adaptively chosen witnesses, requires an analysis of the recursion that we have not done; \cref{ass:mks} states what we use. The cost is one more projection, about 0.6\,KiB, and about 0.05\,s of verification at $2^{26}$.
\end{remark}

We also found, independently of its public report~\cite{labradorissue3}, a defect in the reference LaBRADOR library that skips constant-term constraints; our statements contain none, and Lemur+'s are not affected either (\appref{rem:labbug}).

\paragraph*{Aggregate size, field by field}
\Cref{tab:est} collects the costs and splits the aggregate into its fields. About 30\,KiB of the merged proof, its last LaBRADOR level and the final witness, hardly change between $2^{10}$ and $2^{15}$. Of the roughly 12.5\,KiB of growth, the bitmap ($N/8$ bytes) accounts for 3.9, an extra recursion level and Greyhound's messages for 4.0, the sumcheck ($2\cdot256$\,B per doubling of $N$) for 2.5, $z^*$ for 1.7, and the final witness for 0.5. The bitmap is the only field linear in $N$, and at $2^{20}$ it would take 128\,KiB; a run-length or sparse encoding helps when participation is high or low. \Cref{tab:est} composes separate measurements: the front end with $\omega=5$, and the merged proof with Lemur+'s proof-shape statement for $\omega=6$ and the registered-key parameters. A single run with a legal registry, real signing and opening witnesses and the deployed verifier remains to be done.

\begin{table}[t]
\centering
\caption{$\Scheme$ costs at $\delta\le1.00374$ with the registered-key widths, in KiB; a composition of separate measurements, extrapolated where marked $\dagger$. The registry table has $2^{11}N$ entries; $c^*$ has $\omega=6$ key polynomials (conservative; Lemur+'s script selects $\omega=5$ at $2^{15}$, which saves 1\,KiB). Each field is counted once: $\pi_{\mathsf{sc}}$ includes the final value $\tilde K(\zeta)$. Sources: $z^*$ from Lemur+'s script with $k=6$; the merged proof (with per-part norm checks) from \cref{tab:merge}; $\pi_{\mathsf{sc}}$ and the front end from \cref{tab:e2e} and \appref{tab:scale}. At $N=2^{20}$ the widths do not fit Lemur+'s 32-bit modulus (\cref{tab:pivot}), so only the front end is given. The indented rows split the merged proof by LaBRADOR level (number of recursion levels in brackets; run~1 of each size). The last row, below the rule, gives totals at $\delta\le1.00349$ (128-bit quantum core-SVP); all other rows use $\delta\le1.00374$.}
\label{tab:est}
\scriptsize
\setlength{\tabcolsep}{2.5pt}
\begin{tabular}{@{}lccc@{}}
\toprule
$N$ & $2^{10}$ & $2^{15}$ & $2^{20}$\\
\midrule
Table size & $2^{21}$ & $2^{26}$ & $2^{31}$\\
Bitmap $b$ & 0.13 & 4 & 128\\
$(c^*,W)$ & 6.0 & 6.0 & --\\
$z^*$ & 10.1 & 11.8 & --\\
$\pi_{\mathsf{sc}}$: $8+2\ell'+1$ ring el. & 9.75 & 12.25 & 14.75\\
$\pi_{\mathsf{ev}}+\pi_{\mathsf{sig}}$, merged & 58.7 & 63.3 & --\\
\quad Greyhound messages & 3.50 & 4.00 & --\\
\quad principal level (2 JL proj.) & 6.23 & 6.28 & --\\
\quad recursion levels & 18.75 (5) & 22.21 (6) & --\\
\quad last level & 16.13 & 16.13 & --\\
\quad final witness & 14.13 & 14.64 & --\\
\textbf{Total} & $\approx$\textbf{85} & $\approx$\textbf{97} & --\\
Total with separate proofs & $\approx$135 & $\approx$147 & --\\
\midrule
Verifier: front end & 0.05\,s & 0.08\,s & 0.74\,s\\
Verifier: merged proof & 0.26\,s & 1.05\,s & --\\
\textbf{Verify total} & $\approx$\textbf{0.31\,s} & $\approx$\textbf{1.13\,s} & --\\
Prover (excl.\ Lemur+ witness) & 0.9\,s & 16\,s & $\approx$11\,min$^\dagger$\\
Epoch commitment & 0.2\,s & 7.4\,s & $\approx$3\,min$^\dagger$\\
\midrule\midrule
\multicolumn{4}{@{}l}{\emph{At $\delta\le1.00349$ (quantum core-SVP)}}\\
Total, merged & $\approx$88 & $\approx$99 & --\\
\bottomrule
\end{tabular}

\smallskip{\footnotesize $^\dagger$extrapolated.}
\end{table}

\paragraph*{Heterogeneous stake and varying thresholds}
Nothing in the aggregate depends on how stake is spread or on $T$: $b$ has $N$ bits, $(c^*,W)$ and $z^*$ have fixed encodings (their bounds are set for $|S|=N$), the sumcheck runs over the whole table, and $\pi_{\mathsf{ev}}$ opens it at one point. In 52 runs on five synthetic stake profiles with $w_{\max}=2047$, from equal stakes to a 1\% whale share of 71\%, and four thresholds, every aggregate verifies with unchanged size, and the verifier's front end varies by about 13\,ms at $2^{15}$ (\appref{app:stake}).

\paragraph*{Caveats}
We check correctness with \texttt{principle\_verify}, the composite verifier and the negative tests above; because of \appref{rem:labbug}, the composite verifier alone would not be enough for statements with constant-term constraints, but ours have none. These tests do not establish a negligible completeness error (\appref{app:compl}). The $S_u$, the $A$ table, the sumcheck rounds and \cref{lem:fastx} all parallelize trivially. At $2^{20}$ we measured only the verifier's front end, $\pi_{\mathsf{sc}}$ and $\pi_{\mathsf{sig}}$: the prover needs about 8\,GB for each table of ring elements and the Greyhound witness about 17\,GB, so a full run needs at least 32\,GB.

\section{Comparison}\label{sec:comparison}

\begin{table*}[t]
\centering
\caption{Post-quantum (top) and classical (bottom) schemes for PoS certificates, as of December 2026. Figures are taken from the cited papers or repositories; timings come from different machines and are indicative only. ``All keys'' means that the verifier needs every signer's public key (and, for aggregate signatures, every message).}
\label{tab:compare}
\scriptsize
\setlength{\tabcolsep}{3pt}
\renewcommand{\tabularxcolumn}[1]{>{\raggedright\arraybackslash}p{#1}}
\begin{tabularx}{\textwidth}{@{}l l l l c c X X X@{}}
\toprule
Scheme & Assumption, model & Setup & Signing & Weights & $T$ at verify & Aggregate size & Verifier holds / time & Limits\\
\midrule
\multicolumn{9}{@{}l}{\emph{Synchronized multi-signatures (lattice)}}\\
Squirrel~\cite{fleischhacker2022squirrel} & Ring-SIS, ROM & transparent & non-int. & -- & -- & 572--908\,KB ($N\le8192$) & all keys; 36\,ms & stateful\\
Chipmunk~\cite{fleischhacker2023chipmunk} & Ring-SIS, ROM & transparent & non-int. & -- & -- & 118--164\,KB ($N\le8192$) & all keys; 8--51\,ms & about 30-bit real security~\cite{lemur2026}\\
Lemur~\cite{lemur2026} & MLWE, MSIS, ROM & transparent & non-int. & -- & -- & 185/265/380\,KB ($2^{10}/2^{15}/2^{20}$) & all keys; 15\,ms/0.44\,s/13.4\,s & stateful\\
Lemur+~\cite{lemurplus2026} & MLWE, MSIS, ROM & transparent & non-int. & -- & -- & 53/54\,KB ($2^{13}/2^{15}$), $\approx$56\,KB ($2^{20}$)$^\ddagger$ & all keys; 0.29/0.80\,s & stateful; slot-fresh model only\\
Boneh--Chen--Datta~\cite{boneh2026synchronous} & MSIS, ROM & \textbf{trusted} & non-int. & -- & fixed & 326--415\,KB$^{\S}$ & all keys & stateful; $N$ fixed at setup; large CRS; 100-bit params\\
\multicolumn{9}{@{}l}{\emph{Aggregation of standard signatures by a succinct proof}}\\
Falcon + LaBRADOR~\cite{aardal2024labrador,lyubashevsky2024lazer} & MSIS, MLWE, ROM & transparent & non-int. & -- & -- & 73--89\,KB ($\le2^{13}$); $\approx$75\,KB ($2^{15}$) & all keys, msgs; 3.2/12.8\,s ($2^{13}/2^{15}$) & stateless (Falcon)\\
Orthus~\cite{orthus2026} & lattice, ROM & transparent & non-int. & -- & -- & $\approx$100\,KB ($2^{13}$--$2^{15}$) & all keys, msgs; 1.4/2.9\,s & stateless (Falcon)\\
Aerie~\cite{aerie2026} & lattice SNARK, ROM & transparent & non-int. & -- & -- & $\approx$66\,KiB ($2^{15}$, shared salt) & all keys, msgs; 54\,ms & stateless (Falcon); prover 0.65\,s\\
leanSig + leanVM~\cite{drake2025hashbased,leansig2025,leanmultisig2026} & hash, ROM & transparent & non-int. & -- & -- & 360\,KiB per 1400 sigs; 217\,KiB after recursion & all keys; 7--9\,ms & stateful; 64-bit QROM soundness; params not final\\
STARK-HBS~\cite{khaburzaniya2022starks} & hash, ROM & transparent & non-int. & -- & yes & 129--165\,KB ($\le1024$) & accumulator & one-time keys\\
Moraine~\cite{anthropic2026moraine} & ML-DSA, hash, ROM$^{\P}$ & transparent & non-int. & registered & fixed & 212\,KB registered, 60.9\,KB two layers (683 of $2^{10}$, cat.~1) & 64-B list id; 1.9/0.78\,ms & stateless (ML-DSA-65); unreviewed; $T$ signed\\
\multicolumn{9}{@{}l}{\emph{Threshold and weighted schemes}}\\
Jiang et al.~\cite{jiang2026latticewts} & MSIS, ROM & transparent & \textbf{2 rounds} & yes & yes & grows with $n$ & all keys, weights & 60--100 signers tested\\
Monotone-policy AS~\cite{brodsky2024monotone} & BARGs & CRS & non-int. & yes & policy & poly$(\log N)$ & succinct & asymptotic\\
 PQ-Vault (CC)~\cite{pqvault2026} & ML-DSA, QROM & none & non-int. & yes & fixed & 0.8\,MB ($2^{16}$) & Merkle root & size grows with $T$\\
\textbf{$\Scheme$} & MSIS, MLWE, ROM & transparent & non-int. & \textbf{yes} & \textbf{yes} & $\approx$85/97\,KiB ($2^{10}/2^{15}$; core-SVP 128) & $\CReg$; $\approx$0.3/1.1\,s & stateful; heavy prover; $N\le2^{15}$\\
\midrule
Das et al.~\cite{das2023threshold} & q-SDH, AGM & powers of tau & non-int. & yes & yes & 536\,B & 7 group el.; 8\,ms & not PQ\\
hinTS~\cite{garg2024hints} & AGM, KZG & powers of tau & non-int. & yes & yes & 896\,B & $O(1)$; 17.5\,ms & not PQ\\
Mithril~\cite{chaidos2021mithril} & pairings, ROM & registration & non-int. & lottery & fixed & 102--367\,KB & Merkle root & not PQ\\
\bottomrule
\end{tabularx}
\vspace{2pt}\footnotesize $^\ddagger$At Lemur's target $\delta\le1.0045$; regenerated at our target $\delta\le1.00374$, Lemur+ is about 60--67\,KiB (\cref{sec:bench}). Falcon + LaBRADOR, Orthus and Lemur+ figures for $2^{13}$ and $2^{15}$ are as reported in~\cite{lemurplus2026}. $^{\P}$Registered form adds ring-LWE; the two-layer form adds a hash assumption without a known reduction; NIST category~1, about twice the size at category~3. $^{\S}$Construction~6.2 of~\cite{boneh2026synchronous} with $\tau=1$ ($2^{24}$ slots), $N=2^{10}$--$2^{20}$ (their Table~2); Construction~6.1 gives 351--443\,KB, and $\tau=2$ about 586--778\,KB.
\end{table*}

To our knowledge $\Scheme$ is the first concrete lattice scheme with all four properties. Its verifier keeps a commitment of a few kilobytes instead of 5\,KB per validator, and its arithmetic is $O(N\alpha_w)$, compared with $O(N\omega d\alpha_w)$ for Lemur's aggregate-key computation. End to end, verification is comparable to Lemur+ at $2^{15}$ (about 1.1 versus 0.8\,s). At $2^{20}$ our front end takes 0.74\,s, against 13.4\,s predicted for Lemur's aggregate-key computation, but a full instantiation there needs a larger proof modulus (\cref{tab:pivot}). Equivocation is covered both in the plain model (\cref{thm:eqplain,thm:dh2mlwe}, with FH, for $N=2^{10}$ at the 32-bit modulus) and under registered keys (\cref{thm:eqreg}, with FH$_1$ and the registration predicate), whereas Lemur+ treats only slot-fresh forgeries. Unlike Jiang et al.\ and Boneh--Chen--Datta, signing is non-interactive, $N$ is not fixed at setup (it is bounded by $N_{\max}w_{\max}<q/2$ and, for the proven widths, by the proof modulus, \cref{tab:pivot}), and there is no trusted setup; and compared with compact certificates (0.8\,MB for PQ-Vault at $2^{16}$), aggregates of 85--97\,KiB are  about eight times{} smaller and do not depend on $T$.

Two lines of work have moved quickly in 2026. The first aggregates \emph{standard, stateless} signatures, mostly Falcon, with a lattice proof: LaBRADOR and LaZer~\cite{aardal2024labrador,lyubashevsky2024lazer}, Orthus~\cite{orthus2026}, and Aerie~\cite{aerie2026}, which reaches about 66\,KiB and 54\,ms verification for $2^{15}$ signatures. These aggregates are smaller than ours and need no stateful keys. However, the verifier still holds every public key and message, and none of them certifies stake or lets the verifier choose a threshold. A proof-based aggregator can prove a weighted statement against a committed registry, as we do: in unreviewed notes released by Anthropic, Moraine~\cite{anthropic2026moraine} proves that stock ML-DSA-65 signatures of registered, weighted keys verify, with a 64-byte list identifier at the verifier (212\,KB for 683 of 1024 signers at NIST category~1, or 60.9\,KB with two layers and a hash assumption without a known reduction). There the threshold is signed by every key, so one aggregate serves one threshold, and the security level is category~1 against our core-SVP 128 target. Our sumcheck front end (\cref{sec:construction}) is one way to do that, and it could be combined with such provers. The second line is Ethereum's hash-based plan: leanSig signatures~\cite{drake2025hashbased,leansig2025} aggregated by the leanVM zkVM~\cite{leanmultisig2026}. Its proofs verify in milliseconds and recurse, but a proof for 1400 signatures is about 360\,KiB (217\,KiB after one recursion), and the current parameters claim 128-bit soundness in the ROM and 64 bits in the QROM. A recent SoK~\cite{kumar2026sok} classifies more than 30 post-quantum aggregation and threshold schemes; apart from monotone-policy aggregate signatures, none supports stake-weighted thresholds, which matches \cref{tab:compare}.

The scheme also has clear costs. Aggregates are about 1.4--1.5 times larger than Lemur+ at the same target (85--97 versus 60--65\,KiB), even with the two lattice proofs merged (\cref{rem:mergenorm}). At $2^{20}$ the public bitmap alone takes 128\,KiB. The aggregator and the per-epoch commitment are expensive, with an extrapolated cost of minutes at $2^{20}$. Stateful keys and slow key generation are inherited from Lemur. On the security side, the capped pivot hash with $k=6$ and the corrected widths make $z^*$ larger (10.1--11.8\,KiB at the registered-key widths, 12.2--15.3\,KiB at the plain-model widths), the reductions lose a lot to guessing (\cref{tab:loss}), they rely on the FH assumptions (reduced to search MLWE), and they hold in the ROM only. With Lemur+'s 32-bit proof modulus, the proven widths fit only up to $N=2^{15}$. Finally, the set of participants is public.

\section{Conclusion and Open Problems}\label{sec:conclusion}
$\Scheme$ turns Lemur's non-interactive lattice multi-signatures into a certificate of \emph{stake}: validators sign independently, the verifier holds one short registry commitment, and a single aggregate of about 85--97\,KiB serves every threshold $T\le W$ for $2^{10}$--$2^{15}$ validators at 128-bit core-SVP. The registry binding uses a ring-valued sumcheck with challenges from a set of size $q^8$ and a one-point ring-valued Greyhound opening, merged with Lemur+'s opening proof into one LaBRADOR recursion with a separate norm check for each part. Security reduces to MSIS and (search) MLWE in the ROM: slot-fresh forgeries in the plain public-key model and equivocation with registered keys at the measured parameters, and plain-model equivocation for $N=2^{10}$ with the 32-bit proof modulus; \cref{thm:eqregq} lifts the registered-key case to the QROM under \cref{ass:qks}. These results assume knowledge soundness of the merged proof (\cref{ass:mks}) and, for registered keys, a registration predicate with the signature tail property (\cref{def:reg}), and the parameters are set heuristically at 128-bit core-SVP rather than from the bounds.

Several questions remain open. Two concern assumptions of this paper: an analysis of the merged LaBRADOR recursion with per-part norm checks that yields explicit slack factors and a transcript-preserving extractor, and an efficient registration check that implies the signature tail bound. The most important external one is the QROM knowledge soundness of the proof systems themselves (\cref{ass:qks}). By multi-input measure-and-reprogram~\cite{don2020measure}, Fiat--Shamir in the QROM reduces to post-quantum knowledge soundness of the \emph{interactive} protocols, with a loss polynomial in $q_H$ whose degree grows with the number of rounds; but that knowledge soundness requires quantum rewinding of a multi-round protocol whose extractor uses many transcripts, together with collapse-binding of the Ajtai commitments~\cite{liu2019revisiting}, and we do not know how to do this. A quantum forking lemma for multi-signatures would carry \cref{thm:slot,thm:eqplain} to the QROM, and guessing-free reductions would remove the factors $n_h2^\tau$ and $Q^3$ (\cref{tab:loss}). At $N=2^{20}$ the proven widths exceed Lemur+'s 32-bit proof modulus; a shorter kernel basis for two hashes with equal exponents (norm at most 79), or a proof system with a larger modulus, would close this gap. On the practical side, LaBRADOR needs a fix of its lifting path that collapses constant-term constraints while keeping honest proofs complete (\appref{rem:labbug}); the prover should be run in full at $N=2^{20}$, which needs at least 32\,GB of memory (less with a streamed $A$ table) and would benefit from parallelization; and it would be desirable to hide the set of participants and to get rid of the stateful keys inherited from Lemur.

\section*{Artifact availability}
All code, patches, parameter scripts and raw outputs are in the artifact (\texttt{bench/}\ifanon, provided to reviewers as supplementary material\fi), which will be released publicly on acceptance. Its \texttt{artifact/} folder clones the LaBRADOR reference library at commit \texttt{8b6626b}, applies our 243-line per-part norm patch, builds the registry front end and the merged prover, reruns the measurements of \cref{tab:e2e,tab:merge} and of the stake sweep and the kernel-basis checks, and compares sizes and accept/reject outcomes with the paper. A quick run ($N=2^{10}$) takes a few minutes on one AVX-512 core. Lemur+'s own proofs and the full lattice-estimator runs need Lemur+'s repository, SageMath and the \texttt{lattice-estimator} package; we include our patched scripts and their recorded outputs.

\bibliographystyle{IEEEtran}
\bibliography{references}

\appendices
\renewcommand{\thesection}{\arabic{section}}
\renewcommand{\thesectiondis}{\arabic{section}}
\renewcommand{\thesubsection}{\thesection.\arabic{subsection}}
\renewcommand{\thesubsectiondis}{\thesection.\arabic{subsection}}
\crefalias{section}{appendix}
\section{Deferred proofs}\label{app:proofs}
\subsection{Extraction (\cref{lem:extract})}\label{app:pf:lem:extract}
\begin{proof}[Proof of \cref{lem:extract}]
The extractor of \cref{ass:mks} gives a table $K'$ that opens $\CReg$ at the extracted norm, and binding gives $K'=K$. The rest of the argument consists of three steps, each of which costs a single Fiat--Shamir query, so grinding gains at most a factor $q_{\mathsf{fs}}$. If $c^*$ or $W$ is wrong, each of the eight claims $\langle\rho^{(u)},c^*\rangle+\gamma^{(u)}W$ differs from the true sum except with probability $1/q$, and since the eight pairs come from one query, all eight fail together with probability $q^{-8}$ per query. If some $S_u$ is wrong, let $d_u\in\mathcal{S}$ be the discrepancies, fix an index $j$ with $d_j\ne0$ and condition on the other seven $\lambda_u$: two values of $\lambda_j$ that both hide the error would give $(\lambda_j-\lambda'_j)d_j=0$, impossible since differences in $\mathcal{V}$ are units; so this fails with probability at most $q^{-8}$ per query. Finally, each round of the sumcheck over $\mathcal{S}$ has round-by-round error $2/q^8$, as a nonzero quadratic over $\mathcal{S}$ has at most two roots in a set with unit differences, so the Fiat--Shamir state-restoration error is at most $q_{\mathsf{fs}}\cdot2\ell'/q^8$; with domain-separated prefixes the three terms sum to $q_{\mathsf{fs}}(2+2\ell')/q^8$.
The same extractor gives $\mathsf{op}^*$ (\cref{ass:mks}).
\end{proof}
\subsection{EUF-RK over $\mathcal{W}$ (\cref{lem:euf-w})}\label{app:pf:lem:euf-w}
\begin{proof}[Proof of \cref{lem:euf-w}]
Lemma~4.1 uses $w^*$ in two places. First, it needs $w^*$ to be a unit in $\R_{q'}$. By Lemma~A.1 there~\cite{lyubashevsky2018short}, every $y$ with $0<\|y\|_\infty<q'^{1/\nu}/\sqrt\nu$ is a unit; the hypothesis requires this for $\mathcal{W}'$ (norm at most 2), so it holds for $\mathcal{W}$ (norm 1). Second, the MSIS bound uses $\|w^*\|_1\le2\alpha_w$, and $\|w^*\|_1=\alpha_w$ for $w^*\in\mathcal{W}$. The same bridge applies to the fresh-hint step: if a solver returns $(w,y)$ with $w\in\mathcal{W}$, then $-w\in\mathcal{W}$ and $2w=w-(-w)\in\mathcal{W}'$, so $(2w,2y)$ solves FH$_1$ with the multiplier set $\mathcal{W}'$ of \cref{ass:fh}, with the same success probability.
\end{proof}
\subsection{Slot-fresh security (\cref{thm:slot})}\label{app:pf:thm:slot}
\begin{proof}[Proof of \cref{thm:slot}]
\emph{A fork without the challenge.} Fix an honest label $\hat\jmath$. Let $\mathcal{B}_0$ run $\mathcal{A}$ with every honest secret generated by itself, and sample $\Hagg$ lazily, a whole vector per prefix. A single run \emph{succeeds} if the forgery is accepted, extraction (\cref{lem:extract}) succeeds, and the entry $i^\dagger$ of $\hat\jmath$ lies in $S(b)$, has positive stake and is unused at $t^*$. By \cref{lem:weight} some such honest entry exists, so for uniform $\hat\jmath$ a run succeeds with probability at least $(\mathsf{acc}-\varepsilon_{\mathsf{ex}})/n_h$. We fork at the forgery's prefix query, resampling only coordinate $i^\dagger$, and call the fork successful if both main runs succeed with the same prefix. The two runs then share $(\CReg,b,t^*,\mu^*)$, hence the signer set, the slot $t^*$ and the entry $i^\dagger$, and $\hat\jmath$ is unused at $t^*$ in both.

\emph{What a successful fork gives.} Both extractions give $c^{(0)}-c^{(1)}=\Delta r\,c_{i^\dagger}$ with $\Delta r\in\mathcal{W}'$. Robust homomorphism, at the extracted norms of \cref{ass:mks}, yields an opening of $\Delta r\,c_{i^\dagger}$ at $t^*$ to some $\mathsf{opk}$ with $\wVrfy(\mathsf{opk},\mu^*,\Delta z)=1$.

\emph{Cases.} If $\mathsf{opk}\neq\Delta r\,\mathsf{opk}^\dagger_{t^*}$, HVC position binding breaks; $\mathcal{B}_0$ needs no challenge for this. Otherwise $\Delta z$ is an EUF-RK forgery with multiplier $\Delta r$ for $\hat\jmath$'s one-time key at $t^*$. To use it we couple $\mathcal{B}_0$ with a simulator $\mathsf{Sim}_{\hat\jmath,\hat t}$ that, before running $\mathcal{A}$, embeds an EUF-RK challenge key as $\hat\jmath$'s one-time key at a uniformly guessed slot $\hat t$, generates every other secret, answers all other signing queries itself, and \emph{aborts} if asked to sign with $\hat\jmath$ at $\hat t$ in any execution, including those rewound by the extractor. The guess is independent of $\mathcal{A}$'s view, and on $\hat t=t^*$, which has probability $2^{-\tau}$, the two main runs of a successful fork never ask $\hat\jmath$ to sign at $\hat t$, so they coincide with those of $\mathcal{B}_0$. Note that non-use at $t^*$ alone does not prevent aborts in general (the target may sign at another slot, which aborts when $\hat t$ is that slot); the coupling is needed because the guess is made against the common $t^*$ of the fork, so the factor $2^\tau$ is paid once, inside the fork term. Extraction in $\mathsf{Sim}$ is applied to $\mathcal{A}$ run against $\mathsf{Sim}$ as a stand-alone prover: a rewound run that aborts does not accept, and the per-execution error $\varepsilon_{\mathsf{mx}}$ of \cref{ass:mks} covers this. The challenge oracle is never queried on the success event. The forking lemma, with $\mathsf{frk}\le\varepsilon_{\mathsf{ex}}+\Adv^{\mathsf{pos}}_{\HVC}+2^\tau\Adv^{\mathsf{EUF\text{-}RK}}_{\KOTS}$, gives the bound.
\end{proof}
\subsection{Equivocation with registered keys (\cref{thm:eqreg})}\label{app:pf:thm:eqreg}
\begin{proof}[Proof of \cref{thm:eqreg}]
Let $\mathsf{opk}^{\mathsf{hon}}=\sum_{i\in S(b)}r_i\mathsf{opk}_{i,t^*}$, which is determined by the public keys, and let $G$ be the event that the forgery is accepted, $(c^*,W)$ are the true values for the committed registry, and $\KOTS.\sVrfy(\mathsf{opk}^{\mathsf{hon}},\mu^*,z^*)=1$. We bound the two cases separately.

Suppose first that the forgery is accepted but $G$ does not occur. Consider a reduction that generates \emph{every} honest secret itself and therefore needs no challenge. It runs $\mathcal A$ and applies \cref{lem:extract} when $\mathcal A$ succeeds; since it answers all signing queries on its own, the extractor may rewind $\mathcal A$ freely. If $(c^*,W)$ is wrong, this contradicts \cref{lem:extract}. Otherwise $\mathsf{op}^*$ opens $c^*=\sum r_ic_i$ at $t^*$ to some $\mathsf{opk}^*$ under which $z^*$ verifies, whereas the honest opening gives $\mathsf{opk}^{\mathsf{hon}}$, under which it does not, and two different openings at the same position, both valid at the norms of \cref{ass:mks}, break position binding. This case costs $\varepsilon_{\mathsf{ex}}+\Adv^{\mathsf{pos}}_{\HVC}$.

Now suppose $G$ occurs. The reduction guesses $(\hat\jmath,\hat t)$ and embeds an EUF-RK$[\mathcal{W}]$ challenge there. It generates all other honest secrets, takes the adversarial secrets from registration, and forwards the single signing query of $\hat\jmath$ at $\hat t$ to the challenge oracle. By \cref{lem:weight} some honest $i^\dagger\in S(b)$ is unused, and with probability $1/(n_h2^\tau)$ it is $\hat\jmath$ and $t^*=\hat t$. In that case $z^\dagger=z^*-\sum_{i\neq i^\dagger}r_iz_i$ satisfies the verification equation for $r_{i^\dagger}\mathsf{opk}^\dagger_{t^*}$ and $\mu^*$. The subtracted sum ranges over $S(b)\setminus\{i^\dagger\}$, and $i^\dagger$ is determined only after the coefficients are seen. For each fixed prefix and each fixed omitted index, \cref{def:reg} (and Lemur's tail bound for the honest keys) bounds its norm by $\beta_{\mathsf{tl}}$ except with probability $\varepsilon_{\mathsf{tl}}$; a union bound over the at most $N$ omitted indices and the $q_{\mathsf{agg}}$ prefixes gives the term $q_{\mathsf{agg}}N\varepsilon_{\mathsf{tl}}$. The message and slot are part of the prefix, so their adaptive choice is covered by the same union bound. So $z^\dagger$ is a valid EUF-RK$[\mathcal{W}]$ forgery (\cref{lem:euf-w}); note that this reduction never runs an extractor.
\end{proof}
\iffull
\begin{remark}[Why the proof is split]\label{rem:oneshot}
A more direct proof would embed the challenge first and then extract $\mathsf{op}^*$ with Lemur+'s extractor. But that extractor rewinds the adversary, as Fiat--Shamir extractors in the ROM do. A rewound run may ask the target to sign a \emph{different} message at $\hat t$, which a one-time EUF-RK challenge cannot answer; replaying cached answers covers only repeated messages. The split above avoids the problem: extraction happens only in reductions that know every secret, and the challenge reduction needs only the public $z^*$ and the honest openings. As a side effect, $\Adv^{\mathsf{pos}}_{\HVC}$ is not multiplied by $n_h2^\tau$. \Cref{thm:slot,thm:eqplain} need no split, because their simulators abort on the target's signing query at $\hat t$ in every execution, and the fork's success event excludes that query on the two main runs.
\end{remark}
\fi
\subsection{The claim and sumcheck in the QROM (\cref{lem:scqrom})}\label{app:pf:lem:scqrom}
\begin{proof}[Proof of \cref{lem:scqrom}]
The interactive protocol (the claim copies, the $\lambda$ combination and the sumcheck) is public-coin with round-by-round error $\max(q^{-8},2/q^8)$, as in the proof of \cref{lem:extract}. With no oracle messages, Fiat--Shamir is the BCS transformation of this interactive protocol. Chiesa, Manohar and Spooner show that BCS preserves round-by-round soundness in the QROM with an $O(q_H^2)$ loss~\cite{chiesa2019succinct}.
\end{proof}
\subsection{Equivocation in the QROM (\cref{thm:eqregq})}\label{app:pf:thm:eqregq}
\begin{proof}[Proof sketch of \cref{thm:eqregq}]
Follow the two cases of \cref{thm:eqreg}.
In the case where the forgery is accepted but $G$ fails, the reduction knows every secret and simulates the quantum random oracle with a $2q_H$-wise independent function~\cite{zhandry2012ibe}; its errors are exactly those of \cref{ass:qks}, plus position binding, which is a classical computational assumption. The tail event becomes a search for a prefix whose $r$-vector is bad, a set of density $\varepsilon_{\mathsf{tl}}$, and quantum search makes its cost $O(q_H^2\varepsilon_{\mathsf{tl}})$ instead of $q_H\varepsilon_{\mathsf{tl}}$~\cite{zhandry2019record}. In the challenge branch the reduction runs no extractor, so its query budget is that of one execution of $\mathcal{A}$. It guesses $(\hat\jmath,\hat t)$, generates every secret except the target one-time key, and simulates all oracles with $2q_H$-wise independent functions. Lemur's EUF-RK games program $H$ at two adaptively chosen inputs: the message $\mu'$ that $\hat\jmath$ signs at $\hat t$ and the forgery message $\mu^*$. We obtain them with the two-input measure-and-reprogram theorem of~\cite{don2020measure}: the reduction picks two of the $2q_H+1$ query positions (one may be the final output), measures the input register there, and reprograms $H$ at the measured $\mu'$ and $\mu^*$ to the challenge hashes $h_1,h_3$ of \cref{ass:dh2}, which are distributed exactly as capped random-oracle outputs. The signing query of $\hat\jmath$ at $\hat t$ is answered with the challenge hint $h_1^\top S$; it is valid because $H(\mu')=h_1$ after reprogramming, and the reduction aborts if $\hat\jmath$ is asked to sign any other message at $\hat t$. The theorem bounds the loss of this step by $(2q_H+1)^4$ and gives a view in which a successful forgery is for $\mu^*$ with hint $h_1^\top S$. On this view the remaining hybrids are the classical ones of \cref{thm:eqplain} with one hint: the key switch to $(S+U)A$ costs $\Adv^{\mathsf{DH}}$, and the cases $x\neq0$ and $x=0$ cost $\Adv^{\mathsf{MSIS}}$ and $\Adv^{\mathsf{FH}_1}$; the reductions are QPT because they run $\mathcal{A}$. The collision abort of Lemur's $G_1$ is bounded with the compressed oracle~\cite{zhandry2019record}.
The slot guess contributes $n_h2^\tau$ as before.

\emph{Open steps.} (1) The measure-and-reprogram theorem bounds a success probability; the oracle algorithm must include the signing interface, handle both measurement orders, the final output and the case of no signing query, and supply the signed hint when the signing query is answered. (2) The DH and FH hops must be proved for that simulation. (3) The query count must include all queries of the simulated algorithm. Hence the conditional statement of \cref{thm:eqregq}.
\end{proof}
\subsection{Resampling over a sublattice}
\begin{lemma}[Resampling over a sublattice]\label{lem:subresample}
Let $L:\Z^{n}\to G$ be a group homomorphism and $\Lambda'\subseteq\ker L$ a lattice. For $s\leftarrow D_{\Z^n,\alpha}$ and $\tilde s\leftarrow D_{\Lambda'+s,\alpha}$, the pairs $(s,L(s))$ and $(\tilde s,L(s))$ have the same distribution.
\end{lemma}
\begin{proof}
$L(\tilde s)=L(s)$ because $\tilde s-s\in\Lambda'$. For any fixed $\tilde s$,
\[
\Pr[\tilde s]=\sum_{s\in\tilde s+\Lambda'}\frac{\rho_\alpha(s)}{\rho_\alpha(\Z^n)}\cdot\frac{\rho_\alpha(\tilde s)}{\rho_\alpha(\tilde s+\Lambda')}=\frac{\rho_\alpha(\tilde s)}{\rho_\alpha(\Z^n)},
\]
so $\tilde s\sim D_{\Z^n,\alpha}$. Moreover $s$ and $\tilde s$ lie in the same coset of $\Lambda'$, and the transition is symmetric. Hence the joint law of $(\tilde s,L(\tilde s))=(\tilde s,L(s))$ equals that of $(s,L(s))$.
\end{proof}
\subsection{DH$_r$ from MLWE (\cref{thm:dh2mlwe})}\label{app:pf:thm:dh2mlwe}
\begin{proof}[Proof of \cref{thm:dh2mlwe}]
We follow Lemur's Thm.~3.1. If the given hashes are not in $G_r$, the reduction outputs a random bit, which costs at most $b_r$. Otherwise it reads the exponent pattern $P$ and uses $B=B_P$ and $\Lambda'=\Lambda'_P$.

\emph{$G_0$} outputs $(A,SA,H,h_1^\top S,\dots,h_{r-1}^\top S)$.

\emph{$G_1$} replaces each column $s_i$ by $\tilde s_i\leftarrow D_{\Lambda'+s_i,\alpha}$. By \cref{lem:subresample}, applied columnwise to $s\mapsto H^\top s$ (which determines the hints), $G_1\equiv G_0$.

\emph{Reduction.} On an MLWE instance $(A',T')$ with $T'\in\R_{q'}^{(k-r)\times n}$, set $A=[I_n;A']$. Sample $S$, then $r_i\leftarrow D_{\Lambda'+s_i,\sqrt{\Sigma_1}}$ with $\Sigma_1=\alpha^2I-\alpha_0^2BB^\top$, and output $T=BT'+RA$ together with $(A,H,\text{hints})$. The matrix $\Sigma_1$ preserves $\mathrm{span}(\Lambda')$ and has $\lambda_{\min}\ge\alpha^2-\alpha_0^2\beta^2$ there. By \cref{lem:kbasis}(c) and Lemur's Lemma~2.4, $\eta_\varepsilon(\Lambda')\le\beta\sqrt{\ln(2(k-r)d(1+1/\varepsilon))/\pi}$, so (i) gives $\sqrt{\Sigma_1}\succeq\eta_\varepsilon(\Lambda')$; sampling is efficient by Lemur's Lemma~2.6 with basis $B$ (the ``$+4$'' term, as in Lemur's Lemma~3.5).

\emph{Real case.} $T'=S'A$ with $S'\leftarrow D_{\R^{(k-r)\times m},\alpha_0}$, so $T=(BS'+R)A$ and $x_i=Bs'_i\sim D_{\Lambda',\sqrt{\Sigma_2}}$ with $\Sigma_2=\alpha_0^2BB^\top$. We apply Peikert's theorem~\cite[Thm.~3.1]{peikert2010gaussian} with $\Lambda_1=\Lambda_2=\Lambda'$, within $\mathrm{span}(\Lambda')$. Its first hypothesis is $\sqrt{\Sigma_1}\succeq\eta_\varepsilon(\Lambda')$. For the second, pass to the coordinates $y$ with $x=By$, in which $\Lambda'=\Z^{(k-r)d}$, $\Sigma_2=\alpha_0^2I$ and $\Sigma_1=\alpha^2(B^\top B)^{-1}-\alpha_0^2I$. These commute, and $\Sigma_3=(\Sigma_1^{-1}+\Sigma_2^{-1})^{-1}$ has eigenvalues $\alpha_0^2(1-\alpha_0^2\sigma_j^2/\alpha^2)$, where the $\sigma_j\le\beta$ are the singular values of $B$. By (ii), $\Sigma_3\succeq\eta_r^2I$, i.e.\ $\sqrt{\Sigma_3}\succeq\eta_\varepsilon(\Lambda_2)$. Hence $r_i+x_i$ is $8\varepsilon$-close to $D_{\Lambda'+s_i,\alpha}$, the distribution in $G_1$.

\emph{Random case.} $T'$ is uniform. Writing $r_i=s_i+w_i$ with $w_i\in\Lambda'\subseteq\ker$, we get $T=SA+(BT'+\sum_ia_{i,\cdot}w_i)$, and by \cref{lem:kbasis}(b) $BT'$ is uniform over $\ker_{q'}(H^\top)^n$. So $T=SA+U'$ with $U'$ uniform in the kernel. Since $U\mapsto UA$ maps $\ker^m$ onto $\ker^n$ (Lemur's Lemma~3.4), this equals $(S+U)A$ with $U$ uniform in $\ker^m$, the second distribution of \cref{ass:dh2}.

Finally, the left side of (ii) is maximised over $\alpha_0$ at $\alpha_0^2=\alpha^2/(2\beta^2)$, where it equals $\alpha^2/(4\beta^2)$.
\end{proof}
\subsection{Equivocation in the plain model (\cref{thm:eqplain})}\label{app:pf:thm:eqplain}
\begin{proof}[Proof of \cref{thm:eqplain}]
The prefix of the forgery contains $\mu^*$. The simulator does not know which $\Hagg$ prefix query will be the forgery's, so before answering every $\Hagg$ query whose prefix contains a message not yet hashed, it queries $H$ on that message; this adds at most $q_{\mathsf{agg}}$ message-hash values per run, which $Q\le2(q_{\mathsf{msg}}+q_{\mathsf{agg}}+1)$ counts. Then $h^*=H(\mu^*)$ is fixed before the fork point and common to both runs. The success event is of $\mathsf{eq}$ type: in run $b\in\{1,2\}$ the target $\hat\jmath$ may have signed at $t^*$ a message $\mu^{(b)}\ne\mu^*$ with hash $h^{(b)}$. Let $s\in\{0,1,2\}$ be the number of distinct hash vectors among those that occur. They coincide if the signing query precedes the fork point; after it, run 2 may sign another message or receive a fresh hash value.

\emph{Simulators.} For $s=2$ let $(h_1,h_2,h_3)=(h^{(1)},h^{(2)},h^*)$; for $s\le1$ let $h_1$ be the signed hash (a dummy one, never revealed, if $s=0$) and $h_2=h^*$; we write $r=\max(2,s+1)$ for the number of hashes. The cases $s=0$ and $s=1$ use the same simulator and the same instances (DH$_2$, FH$_1$), so the bound charges two sets of terms, one for $s\le1$ and one for $s=2$. A simulator $\mathsf{Sim}$ receives such hashes, a target key $T$ and the hints, guesses $\hat t$ and the positions of the hashes among the $Q$ message-hash queries (a factor at most $2^\tau Q^3$, which also covers the $Q^2$ positions for $s\le1$), and programs $H$ there. It uses $T$ as $\hat\jmath$'s one-time key at $\hat t$ and answers $\hat\jmath$'s signing query at $\hat t$ on a programmed hash $h_i$ by the hint $h_i^\top S$. It aborts if a guess is wrong, or if $\hat\jmath$ is asked to sign at $\hat t$ a message whose hash was not programmed, in any run, including the runs rewound by the extractors. It generates everything else itself. As in \cref{thm:slot}, the extractors are applied to $\mathcal{A}$ run against $\mathsf{Sim}$, and with correct guesses $\mathsf{Sim}$ never aborts on the two main runs. The programmed hashes are distributed exactly as capped random-oracle outputs, whatever their exponents, and the guesses are independent of $\mathcal{A}$'s view. There are three instances:
\begin{enumerate}[label=(\alph*),leftmargin=*]
\item $\mathcal{B}_{\mathrm{DH}}$ gets a DH$_r$ instance $(A,T,h_\cdot,\text{hints})$ and outputs 1 if and only if the fork succeeds in Case~B below. Every predicate it needs (acceptance, the extracted openings, $\mathsf{opk}=\Delta r\,\mathsf{opk}^\dagger_{t^*}$, the guesses) is computable without $S$. With $T=SA$ it runs the real experiment; with $T=(S+U)A$ it runs the experiment $G_3$ in which the target key is $(S+U)A$. So the probability of Case~B changes by at most $\Adv_{\mathrm{DH}_r}$.
\item $\mathcal{B}_{\mathsf{MSIS}}$ embeds an MSIS challenge as $A_2$, samples the hashes, $S$ and $U$ itself, and runs $G_3$. On a fork in Case~B, $\Delta z^\top A=\Delta r\,h^{*\top}(S+U)A=\Delta r\,h^{*\top}SA$, so $x=\Delta z-\Delta r\,S^\top h^*$ satisfies $x^\top A=0$ and $\|x\|_\infty\le2\beta_\sigma+2\alpha_w\|S^\top h^*\|_\infty$. The verifier checks $\Delta z$ but not $S^\top h^*$, which has a Gaussian tail: for the fresh hash $h^*$, fixed independently of $S$ before the fork, $\|S^\top h^*\|_\infty>\beta_z$ with probability at most $\varepsilon_z$ (complete the square in the moment generating function of $D_{\Z,\alpha}$; each coordinate is a sum over the 45 nonzero coefficients of $h^*$). Outside this event $\|x\|_\infty\le2\beta_\sigma+2\alpha_w\beta_z$, and $x$ solves MSIS when $x\neq0$.
\item $\mathcal{B}_{\mathsf{FH}}$ gets an FH instance ($s=2$) or an FH$_1$ instance ($s\le1$), which is exactly the target's part of the view in $G_3$, without $S$ or $U$, and runs $G_3$. On a fork in Case~B it outputs $\Delta z$ and $w=\Delta r\in\mathcal{W}'$. If $x=0$, then $\Delta z=w\,h^{*\top}S$ solves FH. The solver does not need to know whether $x=0$.
\end{enumerate}

\emph{Cases.} Fork at the forgery's prefix query. As in \cref{thm:slot}, the extractions give an opening of $\Delta r\,c_{i^\dagger}$ at $t^*$ to some $\mathsf{opk}$ with $\wVrfy(\mathsf{opk},\mu^*,\Delta z)=1$. In Case~A, $\mathsf{opk}\neq\Delta r\,\mathsf{opk}^\dagger_{t^*}$, which breaks position binding (with a simulator that knows every secret). In Case~B, (a)--(c) bound its probability by $2^\tau Q^3(\Adv_{\mathrm{DH}_r}+\Adv^{\mathsf{MSIS}}+\varepsilon_z+\Adv^{\mathsf{FH}})$, once for $s\le1$ and once for $s=2$. Position binding is used for openings at the norms of \cref{ass:mks}, including the differenced extracted openings and the scaled target opening. Since \cref{thm:dh2mlwe} covers every exponent pattern, an adversary that makes exponents collide gains nothing. Collisions between hash vectors cost $\varepsilon_{\mathsf{col}}$, and the forking lemma completes the bound.
\end{proof}
\iffull
\subsection{The hint index}
\begin{lemma}[The hint index]\label{lem:index}
Let $\pi=1+X$. In $\R=\Z[X]/(X^d+1)$, $\pi\R$ is a prime ideal of norm 2 with $2\R=\pi^d\R$, and for $m\not\equiv0\pmod{2d}$ we have $X^m-1=u\,\pi^{2^{v_2(m)}}$ with $u\in\R^\times$. Fix pivot hashes with distinct exponents. Let $\Lambda\subseteq\R^k$ be the kernel of the hint map ($h_1$, or $h_1,h_2$), let $h_t$ be the target ($h_2$, or $h_3$), and let $I=h_t^\top\Lambda$. Then $I$ is an ideal of $\R$, and:
\begin{enumerate}[label=(\alph*),leftmargin=*]
\item $I=\pi^J\R$ for an integer $J$ with $1\le J\le v_\pi(\Delta_t)\le3d$, where $\Delta_t=\theta_2-\theta_1$ for one hint and $\Delta_t=\Delta$, the Vandermonde determinant, for two hints;
\item with one hint, $J=\min\{2^{v_2(e_2-e_1)},\,v_\pi(h'_{2,a}-h'_{1,a}):a\le k-3\}$; with two hints, $J$ is found by elimination over the $\pi$-adic completion; either way it is efficiently computable from the hashes;
\item in particular $h_t^\top\Lambda\neq\R$ for every choice of hashes.
\end{enumerate}
\end{lemma}
\begin{proof}
Write $h_i=[1;\bar h_i]$ and $\delta_i=\bar h_i-\bar h_1$. Because the first entry of $h_1$ is 1, $\Lambda=\{[-\bar h_1^\top y;\,y]:y\in\R^{k-1}\}$ with one hint, and with two hints the same set restricted to $\delta_2^\top y=0$. Hence $I$ is the ideal generated by the entries of $\delta_2$ (one hint), or $I=\{\delta_3^\top y:\delta_2^\top y=0\}$ (two hints).

Modulo $\pi$ we have $X\equiv1$, so every monomial is $\equiv1$ and every element of $\mathcal{T}_{\alpha_H}$ is $\equiv\alpha_H$; hence $\delta_i\equiv0\pmod\pi$, which shows $I\subseteq\pi\R$, so $J\ge1$, and gives (c). Conversely, $I$ contains a pure power of $\pi$. With one hint, $\theta_2-\theta_1=\theta_1(X^{e_2-e_1}-1)\in I$; with two hints, $y=(\theta_2^2-\theta_1^2,\,-(\theta_2-\theta_1),0,\dots,0)$ satisfies $\delta_2^\top y=0$ and $\delta_3^\top y=\pm\Delta$, and both are units times powers of $\pi$. An ideal of the Dedekind domain $\R$ that contains $\pi^v$ equals $\pi^J\R$ for some $J\le v$, and $v_\pi(\Delta)=\sum_{i<j}2^{v_2(e_j-e_i)}\le3d$. For (b), an ideal generated by several elements, one of which is a pure power of $\pi$, is $\pi$ raised to the smallest of their valuations, and the entry $\theta_2^2-\theta_1^2$ never attains it.
\end{proof}
\fi
\subsection{FH from MLWE (\cref{lem:fhmlwe})}\label{app:pf:lem:fhmlwe}
\begin{proof}[Proof sketch of \cref{lem:fhmlwe}]
\emph{Step 1: the view.} On $G_r$, $H^\top$ has full row rank modulo every prime factor of $q'$ (\cref{lem:kbasis}(b)); full rank at each factor need not give a common unit minor, so we build a right inverse of $H^\top$ factor by factor and combine the factors by the Chinese remainder theorem. Given $H^\top T$, the reduction lifts it with this right inverse and adds a uniform element of the kernel; since $U\mapsto UA$ is onto the columnwise kernel, this reproduces the law of $T=(S+U)A$. (For the native modulus a common unit minor exists on $G_r$.) Since $h_i^\top U=0$, $H^\top T$ consists of the hints times $A$ and of $c=z^\top A$ with $z=h_t^\top S$. The view is therefore equivalent to $(A,h_\cdot,\text{hints},c)$ plus independent uniform data.

\emph{Step 2: the conditional law of $z$.} Fix a column. Given the hints, $s\sim D_{s_0+\Lambda,\alpha}$ for any integral solution $s_0$ of the hint equations. Its image under $H_t$ is supported on the coset $a+I$, $a=h_t^\top s_0$, and its centre is $\mu=H_t\bar s$, where $\bar s$ is the minimum-norm real solution of the hint equations. In general $\mu\notin a+I$, and $\mu$ need not be integral. By (S) and the linear-image theorem for discrete Gaussians~\cite{gmpw2020}, $z$ is $O(\varepsilon)$-close to $D_{a+I,\sqrt C,\mu}$, independently for the $m$ columns.

\emph{Step 3: the reduction.} Let $G=I_m\otimes\mathrm{Rot}(g)$. On a search-MLWE instance $b=x^\top A$ with $x\leftarrow D_{\Z^{md},\sigma}$:
\begin{enumerate}[label=(\roman*),leftmargin=*]
\item sample $S'\leftarrow D_{\R^{k\times m},\alpha}$ and use its hints, which have the exact marginal; this fixes $a$ and $\mu$;
\item $x_1=gx$ is distributed exactly as $D_{g\R^m,\sqrt{\sigma^2GG^\top}}$, and $x_1^\top A=g\,b$ is computable;
\item sample $y\leftarrow D_{a+I^m,\sqrt{C-\sigma^2GG^\top},\mu}$: choose a uniform coset of $g\R^m$ inside $a+I^m$ and run Peikert's sampler with basis $G$ on it. Since $x_1\in g\R^m\subseteq I^m$, this does not depend on $x_1$;
\item give the adversary $c=g\,b+y^\top A$.
\end{enumerate}
We apply Peikert's convolution theorem~\cite[Thm.~3.1]{peikert2010gaussian}, shifted by $\mu$, with $\Lambda_2=g\R^m\subseteq\Lambda_1=I^m$, $\Sigma_2=\sigma^2GG^\top$ and $\Sigma_1=C-\sigma^2GG^\top$. It needs $\Sigma_1\succeq\eta^2GG^\top$ and $\Sigma_3=(\Sigma_1^{-1}+\Sigma_2^{-1})^{-1}\succeq\eta^2GG^\top$. All these matrices commute with multiplication by $\R$, so both conditions can be checked root by root. With $c_\xi=\alpha^2\lambda(\xi)$ and $v_\xi=|g(\xi)|^2$, they read $c_\xi\ge(\sigma^2+\eta^2)v_\xi$ and $\sigma^2(c_\xi/v_\xi-\sigma^2)\ge\eta^2c_\xi/v_\xi$. Both follow from $\sigma^2(\lambda'-\sigma^2)\ge\eta^2\lambda'$, i.e.\ $u_-\le\sigma^2\le u_+$, an interval that is non-empty exactly under (F) and has $u_+\le\lambda'-\eta^2$. The same conditions make the sampler in (iii) efficient and the masses of the cosets of $g\R^m$ equal up to $O(\varepsilon)$. Hence $z=x_1+y$ is $O(m\varepsilon)$-close to its law in the real view. From an output $w\,z$, the reduction computes $z=w^{-1}(wz)$ over the fraction field of $\R$ and then $x=g^{-1}(z-y)$.
\end{proof}
\begin{remark}[Checking the conditions, and concrete hardness]\label{rem:fhcheck}
Condition (S) holds: $\Lambda_+$ contains $\Lambda'_P$, so Lemur's Lemma~2.4 and \cref{lem:kbasis} give $\eta_\varepsilon(\Lambda_+)\le\beta\cdot5.54$, i.e.\ at most 565 with one hint (registered-key widths, $\alpha=1130$) and 5780 with two hints (plain-model widths, $\alpha=11\,547$).

Condition (F) holds for \emph{every} pair or triple of capped hashes, not only for sampled ones. Take $g$ to be a maximal minor. Then $|g(\xi)|^2$ is one of the squared Pl\"ucker coordinates of $h_t\wedge\bigwedge_ih_i$, so the formula for $\lambda(\xi)$ gives $\alpha^2\lambda(\xi)/|g(\xi)|^2\ge\alpha^2/\|\bigwedge_ih_i(\xi)\|^2\ge\alpha^2/\prod_i\|h_i(\xi)\|^2$, and the cap gives $\|h_i(\xi)\|^2\le3+b_h^2$. Hence $\lambda'\ge\alpha^2/(3+b_h^2)$ with one hint and $\lambda'\ge\alpha^2/(3+b_h^2)^2$ with two. With one hint we can do better: for distinct exponents with $g=\theta_t-\theta_1$ the top minors give $\lambda'\ge2\alpha^2/(3+b_h^2)$, and for equal exponents with $g=\delta_j$ we get $\|h_t\wedge h_1\|^2\ge3\|\delta\|^2$ and $\lambda'\ge3\alpha^2/(3+b_h^2)$. We checked the formula for $\lambda(\xi)$ against the eigenvalues of $H_tPH_t^\top$ (\texttt{bench/params/lam\_root.py}). The ratio must be taken root by root: the global quantity $\lambda_{\min}(C)/s_g^2$ mixes different roots and has a heavy lower tail (over $2\cdot10^4$ sampled pairs its minimum was 4--5 times below the median and still falling).

With $b_h=10$ this gives a source width (standard deviation $\sqrt{u_+}/\sqrt{2\pi}$) of at least 62.8 for FH$_1$ at $\alpha=1130$ and 44.7 for FH at $\alpha=11\,547$. The smallest block sizes of the full lattice estimator~\cite{albrecht2015concrete} over all attacks, with core-SVP bits in parentheses, are: FH$_1$ at the registered-key widths, 782 (228) and 756 (221) for $N=2^{10},2^{15}$; FH at the plain-model widths, 763 (223), 708 (207) and 593 (173) for $N=2^{10},2^{15},2^{20}$.

For Lemur's FH$_1$ ($k=4$, hash $[1;h']$) the same argument gives $\lambda'\ge\alpha^2/\max_\xi\|h(\xi)\|^2$. Condition (F) then needs $\alpha\ge2\eta\max_\xi\|h(\xi)\|$, about 450 for typical hashes, again well above $\alpha=83$.

\iffull
The index is never trivial: since all hashes agree modulo $\pi$, $h_t^\top\Lambda\subseteq\pi\R$ (\cref{lem:index}). We checked \cref{lem:index} against the index $[\R:h_t^\top\Lambda]$ computed from integer Hermite normal forms at $d=8$, and all 40 cases agree. At $d=256$ we sampled $J$ for 3000 hash triples per setting (\texttt{bench/hmod2/}):

\smallskip
{\footnotesize\setlength{\tabcolsep}{3pt}\begin{tabular}{@{}lccccc@{}}
\toprule
$\Pr[J=j]$ (\%) & 1 & 2 & 3 & 4 & 5\\
\midrule
ours, FH (two hints) & 87.6 & 10.9 & 1.33 & 0.13 & 0.03\\
ours, FH$_1$ (one hint) & 93.5 & 6.3 & 0.23 & 0.03 & --\\
Lemur, FH$_1$ ($k=4$, $\alpha_H=60$) & 86.6 & 11.8 & 1.37 & 0.27 & --\\
\bottomrule
\end{tabular}}
\smallskip

The reduction does not depend on $J$. An attacker could try to exploit $z\in a+I^m$, working in a sublattice of index $2^{Jm}$; for distinct exponents ($J\le3d$) this improves the Gaussian-heuristic gap by a factor at most $2^{J/d}\le8$. Without the monomial entries, as in Lemur's hash, $I$ can also have an odd part, with probability about $\sum_\wp N(\wp)^{-3}<2^{-30}$; for the pivot hash with distinct exponents the odd part is always trivial.
\fi
\end{remark}

\section{Kernel bases for every exponent pattern}\label{app:kernel}
Write $h_i=[1;\theta_i;\theta_i^2;a_i]$ with $\theta_i=X^{e_i}$ and $a_i=h'_i\in\R^{k-3}$, let $\delta_{ij}=a_j-a_i$, and for $u,v\in\R^3$ let $u\times v$ be the cross product. Exponents live in $\Z_{2d}$, a set of only 512 elements, so an adversary can make two or three of the relevant hashes share an exponent, and the proof has to cover every pattern. For $k=6$ we use the following bases $B_P$ of a sublattice $\Lambda'_P$ of the kernel of $H=[h_1\cdots h_r]$.
\begin{itemize}[leftmargin=*]
\item \emph{D (three distinct exponents).} The top $3\times3$ block of $H$ is the Vandermonde matrix $M$. With $\Delta=\det M=\prod_{i<j}(\theta_j-\theta_i)$, $\mathrm{adj}=\mathrm{adj}(M^\top)$ and $H_b=[a_1\,a_2\,a_3]$, let $B_{\mathrm D}=\big[-\mathrm{adj}\,H_b^\top;\ \Delta I_3\big]$.
\item \emph{E2 (exactly two equal)}, say $e_1=e_3\ne e_2$. Let $\delta=\delta_{13}$, choose $m$ with $\delta_m\ne0$ and let $\{j,l\}$ be the other two indices. The columns are $(\theta_1\theta_2,-(\theta_1+\theta_2),1;0)$ and, for $x\in\{\delta\times e_j,\delta\times e_l\}$, $\big(\theta_2\rho_1-\theta_1\rho_2,\ \rho_2-\rho_1,\ 0;\ (\theta_2-\theta_1)x\big)$ with $\rho_i=-a_i^\top x$.
\item \emph{E3 (all equal).} With $c=\delta_{12}\times\delta_{13}$, the columns are $(\theta_1,-1,0;0)$, $(0,\theta_1,-1;0)$ and $(-\det[a_1\,a_2\,a_3],0,0;\,c)$.
\item \emph{Two hashes} ($r=2$). If $e_1\ne e_2$, let $N$ be the top $2\times2$ block and $H_r$ the other four rows, and $B=\big[-\mathrm{adj}(N^\top)H_r^\top;\ (\theta_2-\theta_1)I_4\big]$. If $e_1=e_2$, the columns are $(\theta_1,-1,0;0)$, $(0,\theta_1,-1;0)$ and $(-a_1^\top x,0,0;\,x)$ for $x\in\{\delta_{12}\times e_j,\delta_{12}\times e_l\}$, chosen as in E2.
\end{itemize}
\subsection{Proof of \cref{lem:kbasis}}\label{app:pf:lem:kbasis}
\begin{proof}[Proof of \cref{lem:kbasis}]
(a) For D and for two distinct exponents, $N^\top\mathrm{adj}(N^\top)=\det N\cdot I$ gives $H^\top B=0$. For the other bases one checks the three (or two) inner products directly. For example, in E3, $h_1$ is orthogonal to the first two columns, and $h_1^\top(-\det[a_1a_2a_3],0,0;c)=a_1^\top(\delta_{12}\times\delta_{13})-\det[a_1a_2a_3]=0$, while $h_2-h_1=(0;\delta_{12})$ and $h_3-h_1=(0;\delta_{13})$ are orthogonal to $c$. We also verified (a) symbolically at $d=16$ for every pattern (\texttt{bench/params/check\_bases.py}).

(b) Every factor $\theta_j-\theta_i=X^{e_i}(X^{e_j-e_i}-1)$ has $\|\cdot\|_\infty\le2$, and so has every nonzero $\delta_m$. By the invertibility criterion of Lyubashevsky and Seiler (Lemur's Lemma~A.1~\cite{lyubashevsky2018short}), every $y$ with $0<\|y\|_\infty<q'^{1/\nu}/\sqrt\nu$ is a unit (this needs $\nu\ge2$, \cref{sec:assump}), so these elements are units. Thus $H$ has a unit maximal minor modulo $q'$ (D: $\Delta$; E2: $(\theta_2-\theta_1)\delta_m$ on the rows of $1$, $\theta$ and $a_{\cdot,m}$; two hashes: $\theta_2-\theta_1$ or $\delta_m$), so $\ker_{q'}(H^\top)$ is free of rank $k-r$. $B_P$ also has a unit maximal minor: $\Delta^{3}$ for D, $(\theta_2-\theta_1)^2\delta_m^2$ for E2 (rows $\theta^2$, $j$, $l$), and $(\theta_2-\theta_1)^4$ or $\delta_m^2$ for two hashes. A free module map between modules of the same rank with a unit minor is a bijection. In E3, the minors of $B_{\mathrm{E3}}$ and of $H$ are, up to units, the coordinates of $c$. On $G_3$, $c\not\equiv0$ modulo each of the $\nu$ primes $\mathfrak p$ above $q'$, so the first two columns (independent, with unit entries) and the third (tail $c$) give rank three at every $\mathfrak p$, and both maps are bijective factor by factor; this is where $G_3$ is needed (the triple $a,Xa,X^2a$ after \cref{lem:kbasis} has $c=0$). \emph{Probability of $\neg G_r$.} Two independent hashes coincide with probability $1/D_h$; for three, some pair coincides with probability at most $3/D_h$, and all three exponents agree with probability $512^{-2}$. Fix distinct accepted tails $a_1,a_2$ and a prime $\mathfrak p$. If $\delta_{13}$ is parallel to $\delta_{12}$ modulo $\mathfrak p$, then once the pivot coordinate of $a_3$ is fixed (at most $M$ choices), the other two coordinates are fixed modulo $\mathfrak p$, and each residue is attained by at most one weight-$\alpha_H$ tail, since a nonzero difference has $\|\cdot\|_\infty\le2$ and is a unit. So at most $\nu M$ of the $A_c-2$ other accepted tails are bad, which gives the bound on $b_3$ (the cap may correlate the coordinates, which this count allows). For the native modulus each coordinate of $c=a_1\times a_2+a_2\times a_3+a_3\times a_1$ is a sum of six products of weight-14 ternary polynomials and has $\|\cdot\|_\infty\le84$, so every nonzero coordinate is a unit and only $c=0$ over $\R$ remains, which costs $M/(A_c-2)$.

(c) Spectral norms are maxima over the roots $\xi$, and each column of $h'(\xi)$ has norm at most $b_h$ by the cap. For D, $\|B(\xi)\|^2\le\|\mathrm{adj}(\xi)\|^2\|H_b(\xi)\|_F^2+|\Delta(\xi)|^2\le3c_{\mathsf{adj}}^2b_h^2+27$, since three points on the unit circle have $|\Delta|\le3\sqrt3$. For E2, the top block is $-\mathrm{adj}_2A_{12}[\delta]_\times$ restricted to two columns, with $\|\mathrm{adj}_2\|\le2$; its rows are coordinates of $a_1\times\delta=a_1\times a_3$ and $a_2\times\delta=a_2\times a_3-a_2\times a_1$, of norms at most $b_h^2$ and $2b_h^2$. The bottom block has norm at most $2\|\delta\|\le4b_h$, and the first column has norm $\sqrt6$. For E3, $|\det[a_1a_2a_3](\xi)|\le b_h^3$ (Hadamard), $c=a_1\times a_2+a_2\times a_3+a_3\times a_1$ has norm at most $3b_h^2$, and the first two columns contribute at most 2. For two equal exponents, $a_1^\top(\delta\times e_j)=e_j^\top(a_1\times a_2)$, which gives $b_h^2$, and the bottom block has norm at most $\|\delta\|\le2b_h$. We computed $c_{\mathsf{adj}}$ by enumerating all triples (\texttt{bench/params/embed\_bounds.py}; numerical maximum 4.2569), and an independent integer-arithmetic check over all 130\,305 pairs, with outward-rounded cosines, certifies $c_{\mathsf{adj}}\le4.26$; sampled bases have norms 50, 210, 577 and 80 (D, E2, E3, two equal), within the bounds.
\end{proof}

\iffull
\section{Additional measurements}\label{app:bench}
\subsection{Security target of the proofs}\label{app:sis}
The code chooses its commitment ranks with \texttt{sis\_secure}, which accepts an MSIS instance of rank $r$ and norm bound $\beta$ when $\log_2\beta<\min\{\log q,\,2\sqrt{64\,r\log q\log_2\delta}\}$, with $\delta$ hard-coded to $1.00444$ (\texttt{data.h}). This is about Lemur's level, not 128-bit core-SVP. We made $\delta$ a compile-time parameter and reran the benchmarks at $\delta=1.00374$ (our target) and $1.00315$ (\appref{tab:rhf}). The relation check of the five-point Greyhound proof still passes with correct values and fails at the expected constraint with a wrong $y$. \Appref{tab:bench} reports the code's default target; \cref{tab:est} uses $\delta=1.00374$. To check the closed-form rule itself, we logged every (rank, norm) pair that \texttt{sis\_secure} accepted in these runs and evaluated the worst one for each rank (4 to 32) with Dilithium's MSIS estimator ($\ell_2$, $d=64$): the smallest block size is 440, i.e.\ $\delta=1.00373$. The rule therefore matches the estimator at our target and needs no replacement.

\begin{table}[t]
\centering
\caption{Effect of the proofs' security target $\delta$ (\texttt{sis\_secure}). Size in KB / verification time in s. $1.00444$ is the code's default. The 1.00444 rows are separate runs from \cref{tab:bench}; sizes differ by up to 0.1\,KB (the proof-of-work nonce) and times by run-to-run variation.}
\label{tab:rhf}
\scriptsize
\setlength{\tabcolsep}{2.5pt}
\begin{tabular}{@{}llcccc@{}}
\toprule
 & $\delta$ & $2^{20}$ & $2^{22}$ & $2^{24}$ & $2^{26}$\\
\midrule
Greyhound, & 1.00444 & 46.3/0.05 & 50.6/0.13 & 53.7/0.27 & 55.4/0.67\\
5 points, & \textbf{1.00374} & \textbf{53.4/0.07} & \textbf{56.5/0.14} & \textbf{58.1/0.30} & \textbf{58.6/0.70}\\
scalar baseline & 1.00315 & 61.1/0.08 & 64.7/0.16 & 64.8/0.34 & 67.3/0.76\\
\midrule
 & $\delta$ & $2^{18}$ & $2^{20}$ & $2^{22}$ & \\
\midrule
Plain & 1.00444 & 42.1/0.03 & 49.7/0.12 & 48.7/0.50 & \\
LaBRADOR & \textbf{1.00374} & \textbf{48.9/0.04} & \textbf{53.2/0.14} & \textbf{55.3/0.50} & \\
& 1.00315 & 55.5/0.05 & 60.8/0.14 & 62.3/0.54 & \\
\midrule
 & $\delta$ & $N=2^{10}$ & $2^{15}$ & $2^{20}$ & \\
\midrule
Lemur+ & 1.00444 & 44.8/0.05 & 44.7/0.06 & 47.5/0.15 & \\
$\pi_{\mathsf{sig}}$ & \textbf{1.00374} & \textbf{51.7/0.11} & \textbf{54.5/0.19} & \textbf{55.4/0.19} & \\
($\tau=20$) & 1.00315 & 58.5/0.10 & 59.0/0.12 & 62.7/0.24 & \\
\bottomrule
\end{tabular}
\end{table}
\subsection{Lemur+'s proof at our target}\label{app:lemurplus}
Lemur+'s artifact (\texttt{Lemur-plus}, commit \texttt{8b9b1be}; the latest commit, \texttt{0afdbcb} of 10 December 2026, only adds single-thread benchmark controls) vendors the same backend unchanged, so its reported 44--52\,KB proofs are also at $\delta=1.00444$, and its parameter script targets 1.0045 for KOTS and the HVC. We rebuilt it with our patch and ran its end-to-end benchmark ($\tau=12$, $N=2^{10}$): the canonical proof grows from 43.9 to 49.5\,KiB at 1.00374 and 56.5\,KiB at 1.00315, and all checks pass. The HVC's two $\ell_2$-MSIS instances, checked with the same MSIS estimator, also need one more commitment row $\omega$ at 1.00374 ($\delta$ 1.00388, 1.00441, 1.0042 $\to$ 1.00324, 1.0035, 1.0035 for $N=2^{10},2^{15},2^{20}$) and two more at 1.00315. We then regenerated Lemur+'s complete parameter set at $\delta\le1.00374$, $\tau=20$, with its own Sage script (run under the pip-packaged SageMath, with the shape benchmark rebuilt at the same target). It selects $(n,m,\omega,\kappa)=(5,11,6,3)$, $(6,12,5,5)$ and $(7,13,6,5)$ for $N=2^{10},2^{15},2^{20}$, with measured proofs of 51.7, 54.5 and 55.4\,KiB (the 1.00374 row of \cref{tab:rhf}). Its aggregated KOTS signature is 8.25, 10.12 and 11.78\,KiB, the same as our port gives for $z^*$ (\cref{tab:pivot}). So at our target Lemur+ itself is about 60, 65 and 67\,KiB, against the 51--55\,KiB reported at 1.0045. The 1.00315 row uses the proof-shape benchmark with two extra rows $\omega$.
\subsection{Greyhound and LaBRADOR at the default target}
\begin{table}[t]
\centering
\caption{Measured proofs at the code's default target $\delta=1.00444$ (see \cref{tab:rhf} for 1.00374). ``Commit'' runs once per epoch. ``Forced shape'' places the $N$ validators along one matrix dimension (the direct layout).}
\label{tab:bench}
\scriptsize
\setlength{\tabcolsep}{3pt}
\begin{tabular}{@{}lccccc@{}}
\toprule
\multicolumn{6}{c}{Greyhound, balanced layout}\\
Coefficients & $2^{20}$ & $2^{22}$ & $2^{24}$ & $2^{25}$ & $2^{26}$\\
\midrule
Proof (KB) & 45.7 & 50.5 & 53.4 & 50.6 & 54.7\\
Prove / Verify (s) & 0.09/0.05 & 0.26/0.11 & 0.65/0.21 & 1.12/0.31 & 2.12/0.58\\
Commit (s) & 0.05 & 0.29 & 1.26 & 2.34 & 5.79\\
\midrule
\multicolumn{6}{c}{Greyhound, balanced, 5 batched points}\\
Coefficients & $2^{20}$ & $2^{22}$ & $2^{24}$ & & $2^{26}$\\
\midrule
Proof (KB) & 46.3 & 50.5 & 53.6 & & 55.3\\
Prove / Verify (s) & 0.13/0.06 & 0.37/0.13 & 1.30/0.30 & & 4.56/0.77\\
\midrule
\multicolumn{6}{c}{Greyhound, forced shape $m=N$ (direct layout)}\\
$N$ & $2^{10}$ & & $2^{13}$ & & $2^{15}$\\
\midrule
Proof (KB) & 48.7 & & 49.9 & & fails\\
Prove / Verify (s) & 0.15/0.07 & & 1.26/0.61 & & ---\\
\midrule
\multicolumn{6}{c}{Plain LaBRADOR over the registry}\\
Coefficients & $2^{18}$ & $2^{20}$ & $2^{22}$ & $2^{24}$ & $2^{25}$\\
\midrule
Proof (KB) & 42.1 & 49.8 & 48.6 & 51.3 & 56.3\\
Prove / Verify (s) & 0.06/0.03 & 0.19/0.11 & 0.79/0.45 & 3.41/2.01 & 7.11/4.22\\
\bottomrule
\end{tabular}
\end{table}

Proof sizes stay between 42 and 56\,KB throughout, and in the balanced layout verification grows roughly as the square root of the table size. With the validators placed along one dimension, verification grows linearly in $N$ (0.07\,s at $2^{10}$, 0.61\,s at $2^{13}$), and Greyhound's parameter search fails at $2^{15}$, where the outer commitment is no longer secure.
\subsection{Greyhound beyond $2^{26}$}
These runs use the scalar five-point opening; its parameter search depends on the witness norm, which is the same for the ring point. Our multi-point code derives its batching coefficients by Fiat--Shamir, predicts the witness norm with $(\kappa+P)$, and adds a 1.25 safety margin on its square. With this prediction and margin, the parameter search succeeds at every size that fits in the VM's memory (\cref{tab:scale}); larger tables use a streamed witness. The relation check passes at $2^{27}$, $2^{28}$ and $2^{29}$, and fails at the expected constraint when one $y$ is perturbed. Verification grows by about $\sqrt2$ per doubling. Extrapolating to $2^{31}$ ($N=2^{20}$) gives about 67\,KB, 4.5\,s of verification, about 5\,min of proving and 3\,min of commitment, and about 17\,GB of memory, which is a standard server rather than a retuning problem. Sharding the registry by committee remains an option, but it is not needed for correctness.

\begin{table}[t]
\centering
\caption{Five-point Greyhound at $\delta\le1.00374$. ``ext.'' is extrapolated.}
\label{tab:scale}
\scriptsize
\setlength{\tabcolsep}{3pt}
\begin{tabular}{@{}lccccc@{}}
\toprule
Coefficients & $2^{26}$ & $2^{27}$ & $2^{28}$ & $2^{29}$ & $2^{31}$ (ext.)\\
\midrule
Proof (KB) & 58.2 & 57.8 & 59.4 & 63.5 & $\approx$67\\
Verify (s) & 0.71 & 1.08 & 1.60 & 2.25 & $\approx$4.5\\
Prove (s) & 5.7 & 20.4$^\star$ & 36.5$^\star$ & 72.6$^\star$ & $\approx$300\\
Commit (s) & 7.4 & 9.6 & 20.8 & 40.8 & $\approx$170\\
\bottomrule
\end{tabular}

\smallskip{\footnotesize $^\star$streamed witness; the reference code failed from $2^{27}$ on.}
\end{table}
\subsection{Completeness and retries}\label{app:compl}
\emph{Completeness.} We round Greyhound's middle dimension $m$ down to a power of two; rounding it up can push the inner rank to the parameter search's cap and causes intermittent failures. With the ring statement, the composite prover completed in 9 of 9 runs at $2^{21}$ and 6 of 6 at $2^{26}$. With the scalar five-point statement, about 1 in 3 runs at $2^{26}$ had failed, as had 1 in 6 runs of the unmodified reference code; \cref{rem:labbug} gives the likely reason. When the composite prover fails its own check, it retries with a one-byte salt that is hashed into the statement digest, so the verifier recomputes it; it stops after 10 attempts. Across all ring and merged runs we observed one prover failure, recovered by one salted retry, in 33 runs. This is empirical evidence only: we have no analytic bound on the per-attempt failure probability. If every attempt failed with probability at most $p$ conditioned on the earlier attempts, ten attempts would fail with probability at most $p^{10}$, and a $2^{-128}$ contribution would need $p\le2^{-12.8}$; shared witness failures or deterministic overflows would violate this condition. A malicious prover is not bound to ten attempts, so its salt grinding is counted in the Fiat--Shamir query budget.
\subsection{Heterogeneous stake}\label{app:stake}
To see how the running times move with $|S|$, we ran the front end on five synthetic stake profiles with $w_{\max}=2047$ (whole ETH below $2^{11}$, so $N_{\max}w_{\max}<q/2$ as \cref{sec:construction} requires): \emph{equal} ($w_v=32$); \emph{uniform} on $\{1,\dots,w_{\max}\}$; \emph{Ethereum-like} (85\% at 32, 12\% uniform on $[33,w_{\max}]$, 3\% at $w_{\max}$, mimicking consolidation after EIP-7251); \emph{Pareto} ($w_v=\min(w_{\max},\lfloor16w_{\max}/u\rfloor)$, $u$ uniform on $\{1,\dots,N\}$, a tail of index~1); and \emph{whale} (1\% at $w_{\max}$, the rest uniform on $\{1,\dots,16\}$). Signatures arrive in random order and the aggregator stops once $W\ge T$; we also ran the adversarially favourable order, largest stakes first, which gives the smallest signer set. \Cref{tab:stake} summarizes 52 runs at $N=2^{10}$ and $2^{15}$ with $T/W_{\mathrm{tot}}\in\{1/3,1/2,2/3,0.9\}$.

\begin{table}[t]
\centering
\caption{Front end under heterogeneous stake, $N=2^{15}$, $\delta\le1.00374$, one core of the same VM. Top-1\% is the stake share of the largest 1\% of validators; Nak.\ is the Nakamoto coefficient (fewest validators holding more than 1/3) as a fraction of $N$. $|S|/N$ is for random arrival at $T/W_{\mathrm{tot}}=1/3,\,2/3,\,0.9$, and in brackets for largest-first arrival at $1/3,\,2/3$. All runs accept; $\pi_{\mathsf{sc}}$ is 12.25\,KiB in every run.}
\label{tab:stake}
\scriptsize
\setlength{\tabcolsep}{2.2pt}
\begin{tabular}{@{}lrrll@{}}
\toprule
Profile & Top-1\% & Nak. & $|S|/N$ (\%) & Ver.\ front end\\
\midrule
Equal & 1.0 & 33.3\% & 33 / 67 / 90 & 68--75\,ms\\
Uniform & 2.0 & 18.4\% & 33 / 67 / 90 & 67--74\,ms\\
Ethereum-like & 9.6 & 3.5\% & 33 / 66 / 90 \;[3.5 / 8.0] & 64--76\,ms\\
Pareto & 46.5 & 0.32\% & 34 / 65 / 88 \;[0.3 / 5.1] & 63--76\,ms\\
Whale & 71.0 & 0.47\% & 38 / 69 / 91 \;[0.5 / 0.9] & 66--74\,ms\\
\bottomrule
\end{tabular}
\end{table}

All runs accept, $\pi_{\mathsf{sc}}$ is 9.75 / 12.25\,KiB at $N=2^{10}/2^{15}$ in every run, and Greyhound's ring-point relation passes for every profile, so the aggregate of \cref{tab:est} serves any profile and any $T$ unchanged. The verifier's front end moves by about 13\,ms at $2^{15}$ (63 to 76\,ms) as $|S|$ goes from 0.3\% to 91\% of $N$, because $r_v$ expansion and the $E_k$ sums run over signers only, and the merged proof's verification does not depend on $b$. The prover's front end grows from 4.8 to 8.3\,s at $2^{15}$, almost entirely in the aggregation step, which is linear in $|S|$; these timings come from a different session than \cref{tab:e2e} (11.6\,s there) and compare only with each other. At $2^{10}$ the same pattern holds (0.28--0.42\,s prover, 42--47\,ms verifier). A threshold that is not reached is rejected by the $W\ge T$ check (we tested one signer short of $T$), and a wrong $W$ fails the $\mathrm{ct}(S_u)$ check.
\subsection{A defect in the LaBRADOR library}
\begin{remark}[A LaBRADOR defect: constant-term constraints are skipped]\label{rem:labbug}
While investigating these failures we found, independently, a defect in the reference library (\texttt{chihuahua.c}, commit 8b6626b). It had been reported publicly a few days earlier, as issue~\#3 of the \texttt{lattice-dogs/labrador} repository~\cite{labradorissue3}; our observations below confirm and extend that report.

When the library collapses the constant-term ($\Z_q$, ``degree 0'') constraints, its loop does not advance the constraint pointer past a constraint of degree at least 1; it also reads the per-constraint hash at the global index, which would run past the buffer. As soon as a constraint of positive degree comes first, no constant-term constraint is collapsed at all, and the same pointer pattern in \texttt{aggregate\_sparsecnst} skips ring constraints that follow a constant-term one. Greyhound's evaluation check $\langle w,a_r\rangle=y$ is exactly such a constraint, and it is the last of five, so the composite proof does not bind the evaluation: with a claimed value $y+1$, upstream Greyhound produces a proof that verifies (\texttt{bench/ring/labrador\_bug}). Our scalar multi-point openings were affected in the same way in the composite, but not in \texttt{principle\_verify}, on which our correctness checks rest. The ring-valued opening has only degree-1 constraints and is not affected; there, a wrong $y$ is rejected through the composite. Correcting the loop makes a wrong $y$ fail, but it also makes honest proofs fail. We suspect that intermediate values leave the range of the ${\approx}2^{81.8}$ CRT representation before they are reduced mod $q$ in the lifting path, but we have not found a fix, and we are sharing our analysis, a per-level consistency harness and our patches with the maintainers.

The copy of the library vendored by Lemur+ has the same loop, but Lemur+'s statements contain no constant-term constraints (all its constraints have extension degree 4, \texttt{proof\_driver.c}), so its proofs are not affected. The intermittent failures of the scalar statement, and of the reference code at $2^{26}$, may stem from the same path. Every failure we observed involved a constant-term constraint, and with the ring statement we observed one prover failure, recovered by one salted retry, in 33 composite runs.
\end{remark}

\fi
\end{document}